%% file: main.tex
\documentclass[sigconf,nonacm]{acmart}
\usepackage{graphicx} % Required for inserting images

\usepackage{algorithm}
\usepackage{algpseudocode}
\usepackage{booktabs}
\usepackage{diagbox}
\usepackage{mathtools}
\usepackage{siunitx}
\usepackage{pgfplots}
\usepgfplotslibrary{groupplots}
\pgfplotsset{compat=1.18}
\usepackage{tikz}
\usetikzlibrary{decorations.pathreplacing, calligraphy, arrows.meta, calc, shapes.geometric}
\usepackage{todonotes}
\usepackage{cleveref}
\usepackage{bm}

\newcommand{\mat}[1]{\mathbf{#1}}
\renewcommand{\vec}[1]{\mathbf{#1}}

\newcommand{\calC}{\mathcal{C}}
\newcommand{\calD}{\mathcal{D}}

\newcommand{\calM}{\mathcal{M}}

\newcommand{\calP}{\mathcal{P}}
\newcommand{\calQ}{\mathcal{Q}}
\newcommand{\calR}{\mathcal{R}}

\newcommand{\calV}{\mathcal{V}}
\newcommand{\kv}{\mathcal{KV}}

\newcommand{\innerp}[2]{\left\langle #1, #2\right\rangle}
\newcommand{\clamp}{\mathsf{clamp}} 
\newcommand{\eq}{\mathsf{eq}}

\newcommand{\off}{\mathsf{off}} 
\newcommand{\on}{\mathsf{on}} 
\newcommand{\variance}{\operatorname{Var}} 
\newcommand{\softmax}{\operatorname{softmax}} 
\newcommand{\layernorm}{\operatorname{LN}} 
\newcommand{\gelu}{\operatorname{GELU}} 
\newcommand{\erf}{\operatorname{erf}}

\newcommand{\pstar}{\mathcal{P}^*}
\newcommand{\acc}{\mathsf{Accept}}
\newcommand{\gen}{\mathsf{Gen}}
\newcommand{\rej}{\mathsf{Reject}}
\newcommand{\pcs}{\mathsf{PCS}}

\newcommand{\til}[1]{\widetilde{#1}}

\newcommand{\bin}{\{0, 1\}}

\newcommand{\implemurl}{\url{https://github.com/tremblaythibaultl/vtfm}}

\DeclareMathOperator{\prove}{\mathsf{Prove}}
\newcommand{\protophase}[1]{\hline\noalign{\vskip 3pt\hbox to\hsize{\hss\emph{#1}\hss}\vskip 3pt}\hline\noalign{\vskip 3pt}}
\DeclareMathOperator{\verify}{\mathsf{Verify}}
\DeclareMathOperator{\com}{\mathsf{Commit}}
\DeclareMathOperator{\open}{\mathsf{Open}}

\usepackage[lambda,adversary,advantage,operators,sets,landau,probability,notions,logic,ff,mm,primitives,events,complexity,oracles,asymptotics,keys]{cryptocode}
\renewcommand{\sample}{\overset{\mathdollar}{\leftarrow}}
\renewcommand{\pp}{\mathsf{pp}}

\newcommand{\condprsplit}[2]{
  \begin{multlined}
    \Pr\left[\begin{array}{c} #1 \end{array} \ \middle\vert\right. \\
    \left.\begin{array}{c} #2 \end{array}\right]
  \end{multlined}}
\renewcommand{\state}{\mathsf{st}}

\title{Verifiable Tabular Foundation Models}

\author{Ulrich A\"{i}vodji}
\affiliation{%
  \institution{École de technologie supérieure and Mila}
  \city{Montréal}
  \country{Canada}
}

\author{L\'{e}o Gagnon}
\affiliation{%
  \institution{Université de Montréal and Mila}
  \city{Montréal}
  \country{Canada}
}

\author{Marc-Olivier Killijian}
\affiliation{%
  \institution{Université du Québec à Montréal}
  \city{Montréal}
  \country{Canada}
}

\author{Louis Tremblay~Thibault}
\affiliation{%
  \institution{École de technologie supérieure and Mila}
  \city{Montréal}
  \country{Canada}
}
\authornote{Corresponding author: louis.tremblay-thibault@mila.quebec}

\begin{document}

\begin{abstract}
    With the increasing ubiquity of AI systems comes the need for more robust guarantees with respect to those deployed systems.
    Cryptographic primitives such as Verifiable Computation are appropriate tools for certifying critical properties about deployed services in general.
    However, due to the large scale of contemporary AI systems, prior endeavors have struggled to apply advanced cryptographic primitives to AI while maintaining an acceptable level of efficiency.
    Fortunately, the search for more optimized techniques in both AI and cryptography has led to recent advances that make this possible today.
    In this work, we demonstrate for the first time that Tabular Foundation Models (TFMs) can be subjected to Verifiable Computation techniques while maintaining practical performance levels. 
    More precisely, our prototype proves correct classification in the order of seconds.
    To achieve this, we build off of TabPFN v2, an open-weight TFM, and design an efficient SNARK system to prove its correct execution.
    Practical efficiency is attained by exploiting the structure of TabPFN v2 to separate our protocol in offline/online phases, where the offline phase proves in-context learning and may be executed once per training set while the online phase supplies proofs of correct inference.
    Interestingly and of independent interest, this separation yields a new notion of Proof of Learning for free.
    We provide a detailed discussion on this matter highlighting properties specific to this new notion, which we call Proof of In-Context Learning.
    We also make use of recent advances in context compression to make gains in online efficiency at a small cost in offline efficiency and accuracy.
    Our experiments demonstrate online proving times in less than $2$ seconds with proofs smaller than $2$MB verifiable in hundreds of milliseconds.
    We do not claim zero-knowledge for these proofs.
    Compared to prior art focused on proving LLM inference in zero-knowledge, this represents an improvement of up to $50\times$, $12\times$ and $100\times$ respectively.
    %Tabular foundation models (TFMs) perform supervised learning tasks by conditioning their predictions on a dataset supplied at inference time. While cryptographic techniques can establish that predictions were computed using a specified model and context, repeatedly proving computations over the entire context can be computationally expensive. In this work, we introduce a protocol for verifiable TFM inference that amortizes the cost of proving context-dependent computations across subsequent predictions. Our approach exploits the attention structure of TabPFN v2 and leverages context compression and fixed-point quantization to enable efficient proof generation. Our experiments show that, for contexts of up to $8,192$ training rows, online proofs can be generated in approximately $1.6$ seconds and verified in $0.17$ seconds, with proof sizes of approximately $1.5$ MB and negligible loss in predictive accuracy due to quantization. Compared with state-of-the-art approaches for verifiable LLM inference, such as FlashProve, our protocol achieves up to $50\times$ faster online proof generation, $12\times$ smaller proofs, and $100\times$ faster verification on tabular classification tasks, though without zero-knowledge guarantees. Interestingly, our work uncovers a new notion of Proof of Learning which may be of independent interest. We provide a detailed discussion on this matter highlighting properties specific to this new notion, which we call Proof of In-Context Learning.
\end{abstract}

\maketitle
\begin{figure*}[t]
\centering
\input{figures/overview}
\caption{Overview of our protocol.
(1)~TabPFN v2 is pretrained on synthetic datasets and its weights $\calM$ are committed to. 
(2)~In the offline phase, $K$ dummy rows are appended to the training set $\calD$ and the TACO compressor processes them through 12 attention blocks.
Each attention block is comprised of feature attention, item attention and Multilayer Perceptron (MLP).
The key-value cache $\kv$ of the $K$ compressed rows is committed to, and $\pi_\off$ is a proof of in-context learning with respect to $C_\calM$, $C_\calD$ and $C_\kv$.
(3)~In the online phase, the TACO predictor lets the test row attend to the compressed rows, which are read from the cache.
The prover returns the prediction $\hat{y}$ along with a proof of inference $\pi_\on$ with respect to $C_\calM$ and $C_\kv$.}
\label{fig:overview}
\end{figure*}

\section{Introduction}
Current practices in machine learning (ML) model commercialization fail to give users and customers guarantees regarding model trustworthiness.
A client who queries a ML model through an API has no means to check which model produced the answer~\cite{chauvin2026log}.
Service providers may make claims about a model, such as its fairness, its benchmark performance or the result of an audit. 
However, nothing binds the answer returned by the API to the model these claims regard.
A provider may thus serve a cheaper model, or a model other than the audited one, without the client noticing.
Publishing the weights does not remedy this, as the client still has to either trust that the published model is the one being served or recompute the inference itself. 

% OLD 
\if False
As we discuss in~\Cref{sec:related}, recent works have studied the viability of using cryptographic techniques to remedy this state of affairs.
We continue this line of work in that we rely on succinct non-interactive arguments of knowledge (SNARKs) to generate cryptographic attestations (henceforth called ``proofs'') of correct inference with respect to some committed model.
In our case, we focus on Tabular Foundation Models (TFMs), a class of pretrained models that have demonstrated competitive predictive performance on structured data. Similar to LLMs, TFMs rely on transformer architectures and perform in-context learning (ICL). Rather than fitting a model to each new dataset, TFMs process labeled examples alongside test instances to make predictions in a single forward pass, without updating their parameters. While our implementation builds on TabPFN v2, the underlying principles of our protocol extend to other TFMs that support reusable context processing, such as TabICL v2.

TFMs offer an interesting design space for verifiability due to three factors.
First, they are generally smaller than LLMs: TabPFN v2~\cite{hollmann2025accurate} has 7M parameters compared to the 400B model tackled by~\cite{flashprove2026}.
Since the time taken to prove a computation using SNARKs is proportional to the size of this computation, smaller models promise to yield shorter computations which in turn provide faster wall-clock proving times. 
Second, TFMs have proven to be particularly useful in fields such as banking and healthcare~\cite{hollmann2025accurate,baesens2026foundation} where verifiability is a key tool enabling trustworthiness.
Lastly, their transformer-based attention structure allows to easily separate inference work in two distinct phase: a slower offline phase, which is done once per training set, and a concretely efficient online phase for each query or query batch.
\fi

% NEW
In this work, we focus on Tabular Foundation Models (TFMs), a class of models which perform predictions on tabular data.
Performing predictions over tabular data is a problem at the core of operational decision-making across science and industry, where verifiability is a key tool enabling trustworthiness. 
These models, strongly inspired from large language models (LLMs), are pre-trained on a large number of tabular prediction examples and are able to rapidly learn and make decisions from new dataset at inference-time.
This is called in-context learning (ICL): both learning and prediction are done in a single forward pass. 
Since their introduction in 2022, TFMs have rapidly grown in popularity and have recently become the strongest predictors on standard small-to-medium-sized benchmarks, beating classical techniques such as gradient-boosted trees~\cite{erickson2026tabarena}.

Building on recent works studying the verifiability of LLMs~\cite{flashprove2026, qu2025zkgpt, sun2024zkllm}, we leverage succinct non-interactive arguments of knowledge (SNARKs) to generate cryptographic attestations (henceforth called ``proofs'') of correct inference with respect to some committed TFM. Specifically, we focus on the TabPFN v2~\cite{hollmann2025accurate} model, which like most LLMs is based on the Transformer architecture~\cite{vaswani2023attentionneed}. TFMs lend themselves particularly well to efficient verifiability thanks to their relatively small parameter count (7M for TabPFN v2 compared to 400B tackled by ~\cite{flashprove2026}). Since the time taken to prove a computation using SNARKs is proportional to the size of this computation, smaller models promise to yield shorter computations which in turn provide faster wall-clock proving times. Moreover, the structure of TFMs allows to easily separate inference work in two distinct phase: a slower offline phase, which is done once per training set, and a concretely efficient online phase for each query or query batch.

\paragraph{Contributions}
In this work, we co-design a quantization framework for TFMs and a class of SNARKs to prove the correct execution of the quantized model.
We show that the quantization costs in fidelity are negligible compared to the floating-point model.
We exploit the structure of TFMs to separate our proofs into an offline and online phase, enabling concretely efficient online proofs.
Building on prior works from the ML community, we use context compression methods to increase efficiency of the online phase, all the while maintaining the offline/online separation. 
\Cref{fig:overview} depicts our protocol at a high level.
We implement it for evaluation and measure that proofs of correct inference may be generated in as little as $1{.}60$s on 16 CPU threads, weigh $1{.}5$ MB and may be verified in $0{.}17$s.
Compared to the state-of-the-art~\cite{flashprove2026} on the \texttt{folktexts} task~\cite{Cruz_Evaluating_language_models_2024}, that is an improvement of up to $50\times$ in proving time, $12\times$ in proof size and $100\times$ in verification time, albeit without guarantees regarding zero-knowledge.
This comes at a cost as little as $94$ seconds on $192$ cores for $1{,}024$ training rows.
Updating the training set requires running the offline phase again.
Finally, and of independent interest, our work uncovers a new notion of Proof of Learning (PoL) which we call Proof of In-Context Learning (PoICL) and discuss in detail.
Importantly, we do not claim that our system is ``zero-knowledge''.
As such, while our proofs guarantee the integrity of the computation, they may leak information about a model's weights.
We leave adding zero-knowledge as future work.

\paragraph{Organization}
We give a high level technical overview of our protocol in the next Section. 
We introduce preliminaries in~\Cref{sec:prelims} before describing our protocol in~\Cref{sec:protocol}.
In~\Cref{sec:relations}, we lay out the constraint systems for each component of our quantized TFM, and discuss how they are assembled.
We provide an in-depth discussion of the new notion of PoICL in~\Cref{sec:poicl} before presenting an experimental analysis of our protocol in~\Cref{sec:experiments}.
Lastly, we discuss related works in~\Cref{sec:related}.

\section{Technical Overview}
\Cref{fig:overview} gives a high-level view of our protocol.
TFMs and LLMs are both transformer-based models, but their architecture differ in key ways that make TFMs susceptible to faster proving times than LLMs.
One ways in which they differ is that in TFMs, the prediction rows do not attend to each other; they are only dependent on the context rows. 
Concretely, this allows us to depart from prior works~\cite{cryptoeprint:2026/1112,sash,flashprove2026} and exploit attention caching via a two-round protocol as follows.
The first phase takes in as input the set of training rows, proves the correct computation of the compressed attention cache and outputs cryptographic commitments to the cache.
Then, the second phase exploits the small committed attention cache to efficiently generate proofs of correct predictions.
As such, the bulk of the attention work is done once and then cached, independently of the number of future predictions.
Furthermore, the computational shape of prediction is identical across rows. 
This means that prediction is highly parallelizable and proofs of correct prediction can be batched into one to save on proving costs.

Concretely, we start from TACO~\cite{zabergja2026endtoend}, an adaptation of TabPFN v2 which allows to compress the context size.
We quantize this model to fixed-point arithmetic over low bit widths all the while maintaining high fidelity to the base model. 
To verify the correct execution of our quantized model, the verifier performs a GKR-style~\cite{10.1145/2699436} backward walk over the model components, verifying each step at a time.
The correctness of the computational trace of a layer is reduced to Polynomial Commitment Scheme (PCS) openings, or to the correctness of an earlier layer.
The walk culminates in the verification of the last layer which is verified with respect to PCS openings, thereby convincing the verifier of the correctness of the computation.
We make use of the sum-check protocol~\cite{10.1145/146585.146605} for linear components, design custom arithmetizations for the non-linear components and we rely on the GKR-LogUp argument~\cite{cryptoeprint:2023/1284} for look-ups. 
We use the Fiat-Shamir heuristic to render our protocol non-interactive using the BLAKE2s hash function~\cite{10.1007/978-3-642-38980-1_8}.
Lastly, we rely on the Plonky3~\cite{plonky3} implementation of the WHIR PCS~\cite{EC:ACFY25} for our Rust implementation, and we use the Goldilocks field $\FF_p$ with $p = 2^{64} - 2^{32} + 1$ and its quadratic extension as the challenge space $\calC$.

Interestingly, our architecture design underlines a new notion of Proof of Learning~\cite{jia2021proof}, which we call Proof of In-Context Learning.
At a high level, the offline phase of the protocol shows that the attention work with respect to a committed model and a committed set of training rows was processed properly, i.e. that the in-context learning algorithm was correctly executed.
The key-value cache resulting from the attention work is also committed to, binding the service provider to context linked to the model and training data.
In~\Cref{sec:poicl}, we discuss in more details our new notion of PoICL, highlighting differences between PoL and describing the guarantees it offers. 

\section{Preliminaries}
\label{sec:prelims}
\subsection{Tabular Foundation Models}
\label{ssec:tfms}
A Tabular Foundation Model (TFM) is a pretrained neural network
that can solve supervised learning tasks on tabular data.
Consider a dataset
$\calD=\{(\vec x_i,y_i)\}_{i=1}^N$, where each row contains
$F$ features $\vec x_i\in\RR^F$ and a target $y_i$.
Given a new row of features $\vec x$, the goal is to predict
its unknown target $y$ using the examples in $\calD$.

\paragraph{In-context learning.}
In conventional supervised learning, a model is fitted to
$\calD$, typically by optimizing its parameters, before it
can make predictions. In contrast, a TFM takes the dataset
itself as an input alongside the query. Denoting its pretrained
parameters by $\calM$, we write its computation as
\begin{equation}
    \vec r = F_{\calM}(\calD,\vec x),
\end{equation}
where $\vec r$ denotes the output logits (unnormalized
prediction scores).
For classification, applying the softmax function to these scores yields
class probabilities, and the largest score determines the
predicted class.
The network thus learns from the dataset and makes a prediction
within a single forward pass, without updating $\calM$.
This is referred to as \textit{in-context learning} (ICL),
and $\calD$ is referred to as the \textit{context}.
To acquire this ability, the network is pretrained on a large
collection of learning tasks, each consisting of a dataset
and associated queries. In TabPFN v2~\cite{hollmann2025accurate},
these tasks are generated synthetically.
This process of learning how to learn is known as
\textit{meta-learning}. Once pretrained, the same network can
be applied to new datasets without task-specific optimization.
TFMs can achieve strong predictive performance on tabular
tasks, including applications in finance and healthcare
where verifiability is particularly relevant%
~\cite{hollmann2025accurate,baesens2026foundation}.

\paragraph{Transformer architecture.}
TabPFN v2~\cite{hollmann2025accurate}, a prominent open-weight
TFM, uses a two-dimensional Transformer. Like the Transformers
used in LLMs, it processes inputs represented as vectors
(called \textit{tokens}), but arranges them in a grid rather
than a sequence. Its computation relies on the following
primitives :

\begin{itemize}
    \item \textbf{Input embedding} maps a table entry $x$ in
    column $j$ to a vector in $\RR^d$:
    \begin{equation}
        \operatorname{Emb}(x,j)=e(x)+\vec p_j,
    \end{equation}
    where $e:\RR\rightarrow\RR^d$ abstracts the input
    embedding functions and $\vec p_j\in\RR^d$ is a
    column-specific embedding shared across rows.

    \item \textbf{Self-attention} exchanges information
    between tokens. Given a sequence of tokens represented
    by the rows $\vec z_i\in\RR^d$ of
    $\mat X\in\RR^{l\times d}$, it first computes a score
    between each pair of tokens:
    \begin{equation}
        s_{ij} =
        \frac{\innerp{\vec z_i W^Q}{\vec z_j W^K}}{\sqrt d}.
    \end{equation}
    It then updates each token by adding a weighted average
    of the value vectors:
    \begin{equation}
        \vec z_i \gets \vec z_i +
        \sum_{j=1}^{l}\softmax(\vec s_i)_j\,\vec z_j W^V,
    \end{equation}
    where $\softmax(\vec s_i)_j =
    e^{s_{ij}}/\sum_{k=1}^{l}e^{s_{ik}}$.
    The learned matrices $W^Q,W^K,W^V\in\RR^{d\times d}$
    project tokens into query, key and value vectors,
    respectively. Intuitively, the query and key vectors
    determine how much information to retrieve from each
    token, while its value vector determines what information
    is retrieved. An attention mask may restrict the tokens
    contributing to the weighted average and its normalization.
    All tokens are updated simultaneously.

    \item \textbf{Multi-layer perceptron (MLP)} transforms
    each token independently through a small neural network:
    \begin{equation}
        \vec z \gets \vec z +
        \gelu(\vec z W_1+\vec b_1)W_2+\vec b_2,
    \end{equation}
    where $\vec z\in\RR^d$, $d_{\mathrm{ff}}$ is the hidden
    dimension, $W_1\in\RR^{d\times d_{\mathrm{ff}}}$,
    $W_2\in\RR^{d_{\mathrm{ff}}\times d}$,
    $\vec b_1\in\RR^{d_{\mathrm{ff}}}$ and
    $\vec b_2\in\RR^d$ are learned parameters, and
    GELU is an element-wise nonlinear activation.

    \item \textbf{Layer normalization} stabilizes the
    computation by standardizing each token independently
    before applying a learned affine transformation:
    \begin{equation}
        \vec z \gets \vec\gamma\odot
        \frac{\vec z-\mu(\vec z)\vec 1}
        {\sqrt{\variance(\vec z)+\epsilon}}+\vec\beta,
    \end{equation}
    where $\mu(\vec z)$ and $\variance(\vec z)$ are the
    mean and variance of the token's coordinates,
    $\vec\gamma,\vec\beta\in\RR^d$ are learned parameters,
    $\vec 1\in\RR^d$ is the all-ones vector, $\odot$ denotes element-wise multiplication, and
    $\epsilon>0$ is a numerical stability constant.
\end{itemize}
The additions in the attention and MLP updates are called
\textit{residual connections}. These primitives consist of
matrix products, additions and element-wise or normalization
operations, for which we develop constraint systems
in~\Cref{sec:relations}.

Given a dataset $\calD$ and a query $\vec x$, TabPFN v2
proceeds as follows:
\begin{enumerate}
    \item Constructs a grid of embeddings with one token per
    table entry. The dataset forms the $N$ \textit{training rows},
    and the query forms an additional \textit{test row},
    with a placeholder embedding for its unknown target.
    \item Processes the grid through successive Transformer
    blocks, each consisting of:
    \begin{enumerate}
        \item \textbf{Feature attention:} tokens attend to
        other tokens (including themselves) in the same row.
        \item \textbf{Sample attention:} tokens
        attend to tokens in the same column, restricted to
        training rows. Thus, training rows can exchange
        information with one another, while test rows can
        retrieve information from training rows but cannot
        influence them or one another.
        \item \textbf{MLP:} each token is updated independently.
    \end{enumerate}
    Each operation is followed by layer normalization and
    has its own learned parameters.
    \item Applies an output MLP $\operatorname{MLP}_{\mathrm{out}}$
    to the target token of the test row to obtain the logits.
\end{enumerate}

\paragraph{The key-value (KV) cache.}
Although dataset processing and prediction are part of the
same network evaluation, the attention structure allows them
to be performed separately. Sample attention is the only
operation that exchanges information across rows, and it
prevents information from flowing from test rows to training
rows. Consequently, the representations of the training rows
at every layer can be computed without knowing the queries.

Moreover, as can be seen from the definition of attention,
a test token accesses the training tokens only through their
key and value projections. The collection of these projections
for sample attention across all layers and columns constitutes the
\textit{key-value cache}, denoted $\kv$.
For a fixed model and context, inference thus admits the
following decomposition:
\begin{align}
    \kv &= \operatorname{Cache}_{\calM}(\calD),\\
    \vec r &= \operatorname{Predictor}_{\calM}(\kv,\vec x).
\end{align}
The first computation is performed once per dataset; the
second can be repeated for any number of queries.
Caching is an exact computational optimization: it avoids
recomputing the training rows without changing the model's
predictions. This assumes that any context-dependent input
preprocessing state and column embeddings needed for
prediction are also retained.

For a fixed number of features and a fixed model, constructing
the cache involves quadratic attention work in $N$, whereas
the cache size and the attention work per new query grow
linearly in $N$. The independence of test rows also allows
multiple queries to be processed in parallel. We denote
such a batch of queries by $\calQ$ and its logit responses
by $\calR$.
These properties motivate the offline/online separation of
our protocol described in~\Cref{sec:protocol}.

\paragraph{Context compression.}
KV caching avoids repeated dataset processing, but each query
still attends to the entire cached context. To reduce this
cost, TACO~\cite{zabergja2026endtoend} adapts TabPFN v2 to
learn a compressed representation of the dataset.
It consists of two jointly trained Transformer networks,
a \textit{compressor} and a \textit{predictor}, connected
by an MLP.

The compressor processes the $N$ training rows together
with $K\ll N$ additional rows. These additional rows
aggregate information from the training rows, yielding a
smaller grid of $K$ latent rows. After an MLP transformation,
the predictor uses these compressed rows in place of the
original training rows. The networks are trained jointly
to retain information useful for predicting the targets
of test rows.

Context compression and KV caching are complementary:
the compressed rows and their predictor-side KV cache
can both be computed offline, leaving only prediction
with the compressed cache online. Thus, for TACO,
$\operatorname{Cache}_{\calM}(\calD)$ includes context
compression followed by the predictor's cache construction.
In this case, the
cache size and the attention work per query scale with
$K$ rather than $N$. Unlike caching itself, context
compression may change predictions relative to the
uncompressed model, trading predictive accuracy for
computational efficiency. Our protocol exploits both
mechanisms to reduce the cost of proving predictions.

\subsection{Succinct arguments}
\label{ssec:args}
\begin{definition}[Polynomial commitment scheme]
  \label{def:pcs}
    A polynomial commitment scheme $\pcs$ over a field $\FF$ is a quadruple of PPT algorithms $(\gen, \com, \open, \verify)$ such that:
    \begin{itemize}
        \item $\gen(\secparam) \to \pp$ takes as as input security parameters and outputs public parameters $\pp$.
        \item $\com(\pp, f) \to c$ takes as input the public parameters and a polynomial $f \in \FF^{\leq d}[X]$ of degree at most $d$ and outputs a commitment $c$ to this polynomial.
        \item $\open(\pp, c, f, x, y) \to \pi$ takes as input the public parameters, a commitment $c$, a polynomial $f \in \FF^{\leq d}[X]$, an evaluation point $x \in \FF$ and a claimed evaluation $y \in \FF$ of $f$ at $x$ and outputs a proof of evaluation $\pi$.
        \item $\verify(\pp, c, x, y, \pi) \to \acc / \rej$ takes as input the public parameters, a commitment $c$, an evaluation point $x$ and a claimed evaluation $y$ of $f$ at $x$ and a proof of evaluation $\pi$ and accepts or rejects.
    \end{itemize}
    Satisfying the following properties:
    \begin{enumerate}
        \item \textbf{Completeness}: For any polynomial $f \in \FF^{\leq d}[X]$ and all domain elements $x$,
    \[
        \condprsplit{\verify(\pp, c, x, y, \pi) = \acc}{
        \pp \gets \gen(\secparam)\\
        c \gets \com(\pp, f) \\
        y \gets f(x) \\
        \pi \gets \open(\pp, c, f, x, y)
        } = 1.
    \]
    \item \textbf{Evaluation binding}: For any PPT adversary $\adv$, 
    \[
        \condprsplit{
        \begin{array}{c}
            y \neq y' \land \\
            \verify(\pp, c, x, y, \pi) = \acc \ \land \\
            \verify(\pp, c, x, y', \pi') = \acc \\
        \end{array}
        }{
            \pp \gets \gen(\secparam) \\
            (c, x, y, y', \pi, \pi') \gets \adv(\pp)
        } \in \negl.
    \]
  \item \textbf{Knowledge soundness}: For any interactive deterministic polynomial time $\pstar$, there exists an expected polynomial time extractor $\ext^{\pstar}$ such that for any PPT adversary $\adv$,
  \[
        \condprsplit{
            \verify(\pp, c, x, y, \pi) = \acc \ \land \\
            (c \neq \com(\pp, f) \lor y \neq f(x))
        }{
            \pp \gets \gen(\secparam) \\
            (c, x, y, \state_\adv) \gets \adv(\pp) \\
            \pi \gets \pstar(\pp, c, x, y, \state_\adv) \\
            f \gets \ext^{\pstar(\pp, c, x, y, \state_\adv)}(\pp, c, x, y, \pi)
        } \in \negl.
  \]
    \end{enumerate}
\end{definition}

\begin{definition}[Multilinear extension]
    Let $f : \bin^{\nu} \to \FF$ be any function. We denote by $\til{f}$ its \emph{multilinear extension} defined as the unique multilinear polynomial $\til{f} \in \FF^{\leq 1}[X_1, \dots, X_\nu]$ such that $\tilde{f}(\vec b) = f(\vec b)$ for all $\vec b \in \bin^{\nu}$.
    $\til f : \FF^\nu \to \FF$ can be explicitly written as
    \[
        \til f(X_1, \dots, X_\nu) \coloneq \sum_{\vec b \in \bin^{\nu}} f(\vec b) \cdot \eq(\vec b, \vec X)
    \]
    where $\eq(\vec b, \vec X) \coloneq \prod_{i=1}^\nu [(1-b_i)(1-X_i) + b_i X_i]$.
\end{definition}

\begin{lemma}(DeMillo-Lipton-Schwartz-Zippel lemma \cite{DBLP:journals/ipl/DemilloL78,10.1007/3-540-09519-5_73,10.1145/322217.322225})
\label{lem:dmsz}
Let $\FF$ be a field and let $p : \FF^\nu \to \FF$ be a non-zero $\nu$-variate polynomial of total degree $\leq \mathsf{deg}$.
\[
    \Pr_{\vec r \sample \FF^\nu} [p(\vec r) = 0] \leq \frac{\mathsf{deg}}{|\FF|}
\]
\end{lemma}
We next recall the description of the sum-check protocol, which is a fundamental tool for our results.
\begin{definition}[Sum-check protocol~\cite{10.1145/146585.146605}]
\label{def:sumcheck}
Let $\FF$ be a field, $\nu$ a positive integer and $p : \FF^\nu \to \FF$ a $\nu$-variate polynomial of maximum individual degree $\mathsf{deg}$.
The sum-check protocol is an interactive proof between a prover $\calP$ and a verifier $\calV$ to prove the following claim:
\[    
    S \coloneq \sum_{\vec b \in \bin^{\nu}} p(\vec b).
\]
The protocol reduces the veracity of this statement to the evaluation of $p$ at a random point $\vec r \sample \calC^\nu$.
It has soundness error $\nu \mathsf{deg} / |\calC|$ where $\calC$ is the challenge space from which $\vec r$ is sampled.
We defer the full description of the protocol to~\cite{thaler2022proofs}.
\end{definition}

\paragraph{Table look-ups and range checks}
When arithmetizing a computation as circuit to be used by an argument system, it is common to rely on look-up tables to implement computations that are hard to arithmetize.
For example, to express the computation $\exp(a)$ with $a \in \FF_p$, one will typically compute a table $T$ where $T_i = \exp(i)$, and then use a look-up argument to show that a circuit witness holds the value contained in the relevant table position.
Similarly, it is common to have to show that a witness element $x$ is ``small'' (i.e., $x < n$).
In this case, a table containing the range $[0, n-1]$ is constructed and constraint system binds $x$ to a value in this table.
As we will see later, both of these situations arise when arithmetizing transformer computations.
In this work, we use~\cite{cryptoeprint:2023/1284} as our look-up argument.
It expresses $L$ look-ups in a table $T$ as an equality between two sums of fractions, of $L$ and $|T|$ terms, taken at a random challenge $\alpha \sample \calC$.
Its soundness error is of about $(L + |T|)/|\calC|$, and its completeness error is of at most $(L + |T|)/|\calC|$ as $\alpha$ may cancel a denominator.

\section{Our protocol}
\label{sec:protocol}
In this section we present the architecture of our efficient protocol for verifiable TFM predictions.
\paragraph{Two-phase protocol}
Recall from \Cref{ssec:tfms} that in TFMs, training rows do not attend to test rows, and test rows only attend to training rows.
This means that all the work of a forward pass relating to the training rows can be done once, caching the results for subsequent predictions. 
This is especially appealing due to the fact that the attention work of training rows scales quadratically with the number of rows -- for large training sets, this becomes the dominating factor of the computation time. 
Thus, the architecture of TFMs naturally suggests a two-phase protocol wherein a first offline phase is done once and for all queries, and a cheap online phase then uses the results of the previous phase to perform predictions over test rows.
Decoupling the prediction time from the quadratic work over the training set is precisely what will yield efficient online verifiable predictions.
Still, the context cache of TFMs resulting from the first phase grows linearly with the number of training rows, which can become hindering at scale.

\paragraph{Compressing the context}
As a means to achieve efficiency at scale, we use TACO~\cite{zabergja2026endtoend}, an adaptation of TabPFN v2 that increases efficiency by compressing context at a near-zero drop in accuracy.
Doing so slightly increases the cost of the offline phase, but significantly reduces the size of the context cache, thereby reducing the computational cost of the online phase.
At a high level, TACO works by linking two co-trained instances of TabPFN v2 via a MLP.
The first one acts as a ``compressor'' while the second instance takes the role of a ``predictor''.
The compressor takes in the full training set of $N$ rows, and appends to it $K \ll N$ ``dummy'' rows, distinguishable by the model.
Through a forward pass, the training data is condensed into the dummy rows, whose latent representations become the ``compressed'' training set.
Finally, those representations are subjected to a MLP before being fed into the predictor, which also takes as input the test rows and performs prediction as in TabPFN v2.

\paragraph{Offline-online separation}
Once per model checkpoint, the quantized model weights $\calM$ are committed to, yielding a model commitment $C_\calM$.
Then, we split our protocol as follows.
The offline phase is executed once per training set $\calD$, and the online phase is executed once per query batch $\calQ$.
Following TACO's architecture, the offline phase prover takes as input the committed model weights and the training set and generates a proof $\pi_\off$ attesting to the correct execution of the compressor with respect to the model weights underlying $C_\calM$ and the given training set.
As part of this process, the prover computes the key-value attention cache $\kv$ and commits to it.
The proven then sends this commitment $C_\kv$, a commitment to the dataset $C_\calD$ and the offline phase proof to the verifier.
In case the proof verifier, the verifier accepts accepts $C_\kv$ as the commitment to the correct honestly-computed attention cache.
Otherwise, it aborts the protocol.

In the online phase, the verifier sends to the prover its batch of queries $\calQ$.
The prover runs the TACO predictor using the model weights $\calM$ and the attention cache $\kv$.
It generates a set of logit responses $\calR$ and a proof $\pi_\on$ attesting to the correct execution of the predictor and sends this proof as well as the set of responses to the verifier.
The latter verifies the proof against the committed model weights and the accepted key-value cache, and if verification passes, accepts $\calR$ as the genuine logit output from the predictor.
If verification does not pass however, the client aborts the protocol.
Separating the protocol as such allows to decouple the the per-query latency from the context size, yielding a system that is efficient in practice.
The protocol is depicted in~\Cref{fig:protocol}.

\begin{figure*}[t]
\centering
\renewcommand{\pcdefaultmessagelength}{1.5cm}
\procedure[bodylinesep=4pt,colspace=-0.75em,codesize=\footnotesize]{Two-phase protocol for verifiable TFM predictions}{%
\textbf{Prover } \calP(\calM, C_\calM, \calD) \< \< \textbf{Verifier } \calV(C_\calM) \\[][\protophase{Offline phase (once per training set)}]
(\kv, C_\kv, C_\calD, \pi_\off) \gets \prove(\text{Compressor}_\calM, \calD) \< \< \\
\< \sendmessageright*{(C_\kv, C_\calD, \pi_\off)} \< \\
\< \< \acc / \rej \gets \verify(C_\calM, C_\kv, C_\calD, \pi_\off) \\
[][\protophase{Online phase (once per query batch)}]
\< \sendmessageleft*{\calQ} \< \\
(\calR, \pi_\on) \gets \prove(\text{Predictor}_\calM, \kv, \calQ) \< \< \\
\< \sendmessageright*{(\calR, \pi_\on)} \< \\
\< \< \acc / \rej \gets \verify(C_\calM, C_\kv, \calQ, \calR, \pi_\on)\\
}
\caption{Two-phase protocol for verifiable TFM predictions.}
\label{fig:protocol}
\end{figure*}

\paragraph{Design limitations}
Our offline/online design decision enables very efficient query times at the cost of a longer training phase.
While TabPFN was built for label predictions using fixed datasets in fields such as healthcare~\cite{hollmann2025accurate}, other use cases justify architectures with updatable contexts~\cite{lourencco2026context}.
Similarly to TabPFN v2, updating the context in our design implies rebuilding the entire attention cache, and with it its correctness proof, which incurs a significant computational cost.
We leave the exploration of proving the correct execution of updatable-context frameworks as future work.

Further, our architecture inherits the quadratic complexity of TabPFN v2/TACO, which limits the number of training rows that can be considered in practice.
Very recent advances on TFMs support larger training sets~\cite{NEURIPS2025_fc0e3f90,3780338.3782366,jingangtabiclv2,grinsztajn2026tabpfn} yet we leave as future work the adaptation of such systems to a verifiable computation framework.
We note that active context selection or context chunking techniques as proposed in TACO~\cite{zabergja2026endtoend} may be used to scale our current architecture to larger training sets.

Lastly, we note that the negligible completeness error of our argument system holds with respect to our quantized model, and is entirely attributable to the look-up argument of~\cite{cryptoeprint:2023/1284}.
While we empirically show that our quantization maintains high fidelity with the floating-point model, the two may disagree on inputs far from those on which the bit widths of our clamps were chosen, as the clamps then saturate.
Naturally, our protocol can be adapted to such cases by widening the clamps, which may in turn require a larger field, albeit at a cost in performance.

\section{Relations to prove}
\label{sec:relations}
As exposed in \Cref{ssec:tfms}, TFMs mostly follow traditional transformer-based attention architecture. 
In this section, we give in full detail our relational framework to express the correct execution of TabPFN v2.
When relevant, we expose where it differs from prior works.

\subsection{From floating point to integer}
\label{ssec:quantization}
The fundamental mismatch in information representation between ML models and argument systems is a hurdle all verifiable ML endeavors face.
While argument systems are mostly designed to prove relations over integers in prime fields, ML techniques generally represent information using floating-point. 
Fortunately, the field of AI has already explored ``quantization'' in-depth, which is the notion of shrinking the representation of information (often to integer representation) for efficiency purposes.
Although quantization offers a tradeoff between decreased accuracy and increased performance, we must adopt this technique to ever hope to realize an efficient proof system for contemporary ML models such as TFMs.
We describe next how we quantize the TACO model over the Goldilocks field $\FF_p$ with $p = 2^{64} - 2^{32} + 1$ while incurring only a small loss in accuracy.

\paragraph{Fixed-point arithmetic}
A fixed-point number with $f$ fractional bits is an integer $n$ representing the real number $n/2^f$.
Reals are mapped onto the grid of resolution $2^{-f}$ as $x \mapsto \lfloor x \cdot 2^f \rceil$.
The bit-width $b$ of a fixed-point number includes its fractional bits $f$ and defines the range it lives in.
For example, a fixed-point number with $f=2$ and $b=5$ lies in $[-4, 4)$ but is represented by integers in $[-16, 15]$.
Sums of fixed-point numbers over the same $f$ result from simple addition over their integer representatives.
The product $$\frac{n_1}{2^{f_1}} \cdot \frac{n_2}{2^{f_2}} = \frac{n_1n_2}{2^{f_1 + f_2}}$$ has $f_1 + f_2$ fractional bits.
An accumulator holding sum of $m$ such products keeps $f_1 + f_2$ fractional bits but grows to a total bit width of up to $b_1 + b_2 - 1 + \lceil \log_2 m \rceil$. 

To comply with argument system requirements, integers representatives of fixed-point numbers are canonically embedded into a prime field $\FF_p$.
As such, one must be careful to choose fixed-point bit widths such that the result of inner products do not exceed $p$ to avoid causing wrap-arounds which would break the semantic of the computation. 

\paragraph{Clamping} 
We use clamping to control the integer bit width growth across the computation.
Clamping an accumulator $a$ down to $b$ signed bits can be written as:
\[
    \clamp_b(a) \coloneq \min(\max(a, -2^{b-1}), 2^{b-1} -1).
\]
Following the approach of DeepProve~\cite[Appendix C]{cryptoeprint:2026/1112}, we arithmetize this relation as follows.
We split $a$ into a low and a high part where the low part is the output when no clipping occurs and a look-up on the high part decides whether clipping occurs.
The prover supplies the high part $u \coloneq \lfloor a / 2^{b-1} \rfloor$ as advice, and the low part is defined as $v \coloneq a - 2^{b-1} \cdot u$.
The value $v$ is then subjected to a range check in the range $[0, 2^{b-1}-1]$.
Observe that $a$ lies in $[-2^{b-1}, 2^{b-1}-1]$ exactly when $u \in \{-1, 0\}$, and that $a$ lies above this range when $u \geq 1$ and below it when $u \leq -2$.
The prover further supplies two selector bits $\mathsf{hi}$ and $\mathsf{lo}$ as advice, and a look-up enforces that $(u, \mathsf{hi}, \mathsf{lo})$ is a row of the public table
\begin{align*}
    T_\mathsf{clip} \coloneq {} & \{ (u, 0, 0) : u \in \{-1, 0\} \} \\
    & {} \cup \{ (u, 1, 0) : 1 \leq u < 2^{c-1} \} \\
    & {} \cup \{ (u, 0, 1) : -2^{c-1} \leq u \leq -2 \},
\end{align*}
where $c$ is a chosen small constant ($c = 10$ in our implementation).
In other words, $\mathsf{hi}$ is set exactly when $u \geq 1$ and $\mathsf{lo}$ exactly when $u \leq -2$.
Finally, the output of the clamp is computed as
\[
    y \coloneq a - (\mathsf{hi} + \mathsf{lo}) \cdot a + (2^{b-1} - 1) \cdot \mathsf{hi} - 2^{b-1} \cdot \mathsf{lo},
\]
which sets $y$ to $a$ when $\mathsf{hi} = \mathsf{lo} = 0$, to $2^{b-1} - 1$ when $\mathsf{hi} = 1$ and to $-2^{b-1}$ when $\mathsf{lo} = 1$.

These constraints leave no choice to the prover.
Indeed, the range check on $v$ and the look-up on $u$ show that $2^{b-1} \cdot u + v$ is an integer in $[-2^{b+c-2}, 2^{b+c-2}-1]$, which is equal to $a$ over $\FF_p$ by definition of $v$.
Euclidean division being unique, $u$ and $v$ are the quotient and the remainder of $a$ divided by $2^{b-1}$, and $T_\mathsf{clip}$ then determines $\mathsf{hi}$ and $\mathsf{lo}$ from $u$.
As such, any accepted advice yields $y = \clamp_b(a)$.

Our construction differs from that of DeepProve in its treatment of the high part.
DeepProve splits the high part into several chunks of $k$ bits.
Each chunk is looked up into a zero or a sign indicator, and the output is computed from a product of all indicators.
Instead, we look the high part up once, in a table of $2^c$ rows.
As such, clamping costs us only three advice values ($u$, $\mathsf{hi}$ and $\mathsf{lo}$), one look-up, one range check of $b-1$ bits and one Hadamard product argument (cf.~\Cref{ssec:linear}).
Its soundness error is at most the sum of those of these three arguments, which we give in~\Cref{ssec:args,ssec:linear}.
Note that a poor choice of $c$ may lead to an imcomplete argument system, i.e., a system for which a valid computational trace has no valid witness.
To avoid this, we perform a static analysis of the model's weights bit widths, and take into account the size bounds on intermediary elements of the computational trace to ensure $c$ is large enough to guarantee completeness.

\paragraph{Rescaling}
Complementarily to clamping, which controls the integer bit growth, rescaling controls the fractional bit growth.
An accumulator $a$ with $f_a$ fractional bits is rescaled to $f$ fractional bits by a $s$-right bit shift (i.e., division by $2^s$) where $s \coloneq (f_a - f)$:
\[
    q \coloneq \lfloor a / 2^s \rfloor, \quad r = a - 2^s \cdot q \in [0, 2^s-1].
\]
The correctness of rescaling is proven as follows.
The prover supplies $r$ as advice, which is subjected to a range check in the range $[0, 2^s-1]$.
The quotient is not supplied by the prover.
Instead, it is defined as $q \coloneq 2^{-s} \cdot (a-r)$, with $2^{-s}$ being the multiplicative inverse of $2^s$ over $\FF_p$.
Note that for soundness purposes, $q$ must also be shown to be small.
Recall that the quotient is defined as $q \coloneq 2^{-s} \cdot (a - r)$ over $\FF_p$, so that $a = 2^s \cdot q + r$ holds over $\FF_p$ for any $r$ the prover supplies.
The range check on $r$ thus leaves the prover with $2^s$ valid choices of $r$, each defining a different field element $q$.
Only one of them, namely $r = a \bmod 2^s$, yields the quotient of $a$ by $2^s$.
To rule out the others, it suffices to show that $q$ is small, which is guaranteed by the previously discussed clamping procedure.

More precisely, the clamp of a linear layer takes as input the quotient $q$ of its rescaling.
It decomposes this input as $q = 2^{b-1} \cdot u + v$, where the look-up in $T_\mathsf{clip}$ shows that $u \in [-2^{c-1}, 2^{c-1}-1]$ and the range check shows that $v \in [0, 2^{b-1}-1]$.
As such, $q$ represents an integer in $[-2^{b+c-2}, 2^{b+c-2}-1]$, and $2^s \cdot q + r$ is an integer of absolute value at most $2^{s+b+c-2}$.
The accumulator $a$ is also a bounded integer, as it is a sum of products of inputs and weights of known bit widths.
Provided both bounds are below $2^{62}$, the two sides of $a = 2^s \cdot q + r$ differ by less than $2^{63}$ in absolute value, which implies equality over the integers.
It follows that $q = \lfloor a / 2^s \rfloor$ and $r = a \bmod 2^s$.
As the quotient is computed by the circuit rather than supplied, the range check on $r$ is the only argument in rescaling.
Its soundness error is therefore that of this range check (cf.~\Cref{ssec:args}).

The rescalings of our model which are not followed by a clamp are constrained by a range check or a look-up on $q$.
We verify the bounds on $a$ and $q$ once per model through a static analysis of the bit widths of its weights and of its clamps.
% Very recent work~\cite{kubler2026attention} studies attention quantization for TFMs.

\paragraph{Quantization of weights}
In order to minimize information loss due to quantization, we quantize the model weights per-row.
Indeed, rows within a matrix carry different magnitudes, so selecting a single quantization resolution at equal bit width for an entire matrix would cause information loss at the rows having a very small magnitude.
The resolutions are powers of two so that rescaling follows through as above.
For each row, we choose the finest resolution which holds its weights in 16 signed bits, i.e., row $i$ gets the largest number of fractional bits $f_i$ such that $2^{f_i} \cdot \max_j |w_{ij}| \leq 2^{15} - 1$.
The weights $w_{ij}$ of row $i$ are then mapped to their integer representative $\lfloor w_{ij} \cdot 2^{f_i} \rceil$.
The granularity of having one resolution per row comes at a cost: the accumulators for different rows carry different fractional bit widths, which complexifies the rescaling process.
Indeed, proving the rescaling of a layer then requires one power of two and one range check width per distinct resolution of its matrix, instead of a single one of each.
Thankfully, we can avoid this cost as follows.
After model weights are translated to fixed-point numbers with a per-row resolution, we scale these numbers to the finest resolution in the whole matrix.
We let $f_{\max} \coloneq \max_i f_i$ denote the number of fractional bits of this finest resolution.
Since all resolutions are powers of two, this amounts to multiplying the integer representative of every weight of row $i$ by $2^{f_{\max} - f_i}$. 
This multiplication is exact and leaves the real number each weight represents unchanged.
Model biases are handled accordingly by rounding them to their row accumulator's resolution and multiplying their integer representatives by the same factor $2^{f_{\max} - f_i}$.
As such, every accumulator of row $i$ is exactly multiplied by $2^{f_{\max} - f_i}$.
Doing so does not change the semantics of the computation due to the following rescaling step.
In other words, by construction, the quotient resulting from rescaling is invariant to such resolution modifications.
This technique comes at a small cost in bit-width of fixed-point model weights, which we can afford by choosing a prime field large enough to not cause wrap-arounds.
In our implementation, we use the Goldilocks field which is sufficient: the scaling widens the weights from 16 to at most 20 bits, and our static analysis bounds every accumulator of the linear layers to 51 bits.
The widest integers of the model are the products of layer normalization, which the same analysis bounds to 61 bits.
In comparison, $\FF_p$ holds signed integers of up to 63 bits without wrap-around.

\subsection{Linear relations}
\label{ssec:linear}
\paragraph{Matrix products}
As highlighted in~\Cref{ssec:tfms}, the bulk of the attention work of TFMs takes the form of matrix multiplications.
For example, in the feature attention phase, each token has a query and a key vector, which must be multiplied with each other across tokens in the same row.
This computation may be represented by a matrix product where the rows (resp. columns) are the query (resp. key) vectors.
Fortunately, such a matrix product may be proven correct using the sum-check protocol~\cite{10.1145/146585.146605,10.1007/978-3-642-40084-1_5} as follows.
Let $\mat A, \mat B, \mat C \in \FF_p^{n \times n}$ such that $\mat A \times \mat B = \mat C$ and let $\til{\mat A}, \til{\mat B}, \til{\mat C}$ denote their respective multilinear extensions.
By the uniqueness of multilinear extensions, we have that $\til{\mat C}(\vec x, \vec y) = \sum_{\vec b \in \bin^{\log n}} \til{\mat A}(\vec x, \vec b) \cdot \til{\mat B}(\vec b, \vec y)$.
It follows that one can prove that $\til{\mat C}(\rho, \sigma)= S$ for some $\rho, \sigma \in \calC^{\log n}$ by engaging with the verifier in the sum-check protocol for the polynomial $f(\vec z) \coloneq \til{\mat A}(\rho, \vec z) \cdot \til{\mat B}(\vec z, \sigma)$.
Recall from~\Cref{def:sumcheck} that the sum-check protocol ends in the verifier evaluating $f$ at a random point $\alpha \in \calC^{\log n}$ defined over the course of the protocol.
This evaluation is generally not performed by the verifier -- instead, the prover uses a PCS to provide the verifier with a proof that $f(\alpha)$ equals the claimed value with respect to commitments to $\til{\mat A}$ and $\til{\mat B}$.
With this, the verifier is convinced that $\til {\mat C}(\rho, \sigma) = S$, which by~\Cref{lem:dmsz} is sufficient to convince the verifier that $\mat C$ was computed correctly, without having to disclose it fully to the verifier.
This generalizes to non-square matrices in a straightforward manner.

While this enables proving a single matrix product (i.e., the key-query computation in a single row), one may batch several matrix products of the same shape to gain efficiency as follows.
Let $m$ denote the number of $n \times n$ matrix products to be proven.
We define polynomials with $\log m$ supplementary variables as follows.
Slightly abusing notation, let $\mat A'(\vec i, \cdot, \cdot) \coloneq \mat A_\vec i$ denote the $\vec i$-th query matrix and $\mat B' \coloneq \mat B_\vec i$ denote the $\vec i$-th key matrix.
Then, the polynomial
\[
    \til{\mat C}'(\vec w, \vec x, \vec y) = \sum_{(\vec b_1, \vec b_2) \in \bin^{\log m + \log n}} \eq(\vec b_1, \vec w) \cdot \til{\mat A}'(\vec b_1, \vec x, \vec b_2) \cdot \til{\mat B}'(\vec b_1, \vec b_2, \vec y) 
\]
batches the different matrix products across the $\vec w$ axis.
Again, one may prove that $\til{\mat C}'(\tau, \rho, \sigma) = S'$ for some $\tau \in \calC^{\log m}$ and $\rho, \sigma \in \calC^{\log n}$ by engaging with the verifier in a sum-check protocol for the polynomial
\[
    g(\vec z_1, \vec z_2) \coloneq \eq(\tau, \vec z_1) \cdot \til{\mat A}'(\vec z_1, \rho, \vec z_2) \cdot \til{\mat B}'(\vec z_1, \vec z_2, \sigma)
\]
Doing so yields a single $\log m + \log n$-round sum-check to prove the correct computation of the feature attention scores.
After the softmax on these scores, the weighted sum of the tokens' running values is computed with a product of the same form.
Over the first $\log m$ rounds, the polynomial has degree 3, whereas it has degree 2 during the remaining rounds.
As such, the soundness error of this sum-check is of $(3\log m + 2 \log n)/|\calC|$, plus $(\log m + 2 \log n)/|\calC|$ for the random choice of $(\tau, \rho, \sigma)$ by~\Cref{lem:dmsz}.
This batching technique and soundness analysis function analogously for sample attention.
For linear layers and for test rows attending to training rows, the weight matrix is shared across all matrix products, but the idea remains unchanged.

\paragraph{Zero-check}
An equality statement $\vec a = \vec b$ is generally proven correct by rewriting it as $\vec a - \vec b = \vec 0$, having the verifier sample a random $\rho \sample \calC^\nu$ and having the prover show that $\til{\vec a}(\rho) - \til{\vec b}(\rho) = 0$.
By~\Cref{lem:dmsz}, the last equality holding implies with high probability that the first equality holds.
A proof that a sum of vectors is null is thus an important and widely reused component of any complex proof system.
By linearity, weighted sums follow in a straightforward manner: showing that $\sum_j c_j \vec v_j = \vec 0$ reduces to proving that $\sum_j c_j \til{\vec v}_j(\rho) = 0$.
For vectors of length $2^\nu$ and $\rho \sample \calC^\nu$, the soundness error of the zero-check is of $\nu / |\calC|$, as a non-zero vector has a non-zero multilinear extension of total degree at most $\nu$. 

\paragraph{Hadamard product}
While the previously discussed linear relations allow to constrain weighted sums between committed and witness values, parts of the computation we aim to arithmetize (e.g., division, square root) require multiplying two witness elements together.
Generalizing to vectors, we write the Hadamard product $\vec a \odot \vec b = \vec c$ if $\vec a_i \cdot \vec b_i = \vec c_i$ for all $i$. 
To prove this relation, we proceed similarly as with matrix products and consider the MLE $\til{\vec c}(\vec r) = \sum_\vec x \eq(\vec r, \vec x) \cdot \vec a(\vec x) \cdot \vec b(\vec x)$.
We then employ a sum-check protocol for the cubic polynomial $f(\vec x) = \eq(\rho, \vec x) \cdot \til{\vec a}(\vec x) \cdot \til{\vec b}(\vec x)$ to show that $\til{\vec c}(\rho) = S$ for some claimed $S$.
As $f$ has degree 3 in each variable, the soundness error of this sum-check is of $3\nu / |\calC|$ for vectors of length $2^\nu$, plus $\nu / |\calC|$ for the random choice of $\rho$ by~\Cref{lem:dmsz}.

\subsection{Non-linear relations}
\label{ssec:nonlinear}
With arithmetization of linear relations in hand, we now describe the arithmetization of non-linear relations, i.e. attention softmax, layer normalization and gaussian error linear unit (GELU) from the MLP.
For ease of exposition, we describe the relations for a single attention head and for power-of-two vector sizes.
Different dimensions are handles in a straightforward manner using padding and masks.
We start by describing our division and vanishing product non-linear relations, which will come in handy for the later relations.

\paragraph{Division}
Division is an important building block in transformer-based architecture.
As we will see later, it comes up in several different components, such as computing the softmax or the embedding normalization.
The aim is to show that, given an integer $a$ and a divisor $d$, prover-supplied advice $q, r$ satisfy $a = q \cdot d + r$ and $0 \leq r < d$.
For efficiency reasons, we batch these statements and apply the proof to the resulting vectors.
In other words, for $n$ such statements, we consider the $n$-dimensional vectors $\vec a, \vec d, \vec q$ and $\vec r$ and prove the relation pointwise over these vectors.
One Hadamard product is performed to prove the $\vec q \odot \vec d$ relation and one zero-check is used to show that $\vec a - \vec q \odot \vec d - \vec r = \vec 0$.
Finally, two range checks (cf.~\Cref{ssec:args}) are invoked.
The first one constrains $\vec r_i \in [0, 2^k - 1]$ for all $i \in [n]$ with $k$ the bit width of the largest possible divisor $d$, which shows that $\vec r_i \geq 0$.
The second range check constrains $\vec d_i - \vec r_i - 1 \in [0, 2^k-1]$, which shows that $\vec r_i < \vec d_i$.
Similarly as with rescaling, the quotient must also be shown to be small: otherwise, the prover may pick any $\vec r_i$ in range and set $\vec q_i \coloneq (\vec a_i - \vec r_i) \cdot \vec d_i^{-1}$ over $\FF_p$.
In our model, every such quotient is subsequently range-checked or clamped.
The relation then holds over the integers provided the bounds proven on its terms keep $|\vec a_i - \vec q_i \vec d_i - \vec r_i|$ below $p$, which the static analysis of~\Cref{ssec:quantization} ensures once per model.
Euclidean division being unique, it follows that $\vec q_i = \lfloor \vec a_i / \vec d_i \rfloor$ and $\vec r_i = \vec a_i \bmod \vec d_i$.
The soundness error of the division argument is at most the sum of those of its Hadamard product, of its zero-check and of its two range checks.
For $n = 2^\nu$ statements, the first two amount to $5\nu/|\calC|$ (cf.~\Cref{ssec:linear}), which the range checks largely dominate (cf.~\Cref{ssec:args}).
In contrast, DeepProve~\cite{cryptoeprint:2026/1112} never divides by a witness value.
It follows zkLLM~\cite{sun2024zkllm} by committing to an approximate result and checking the closeness of this result to the target.

\paragraph{Vanishing products}
The vanishing product argument is a tool that allows to show that in a given matrix, each row contains at least one null entry.
It functions by taking the product of each row, and constraining that the resulting vector equals $\vec 0$.
For this component, we follow DeepProve~\cite{cryptoeprint:2026/1112} and borrow the interactive proof of~\cite{DBLP:conf/crypto/Thaler13} for a binary tree of multiplication gates, which we apply to all rows at once.
More specifically, let $\mat M$ be a matrix in $\FF_p^{2^\ell \times 2^k}$, whose rows and columns we index by $\bin^\ell$ and $\bin^k$ respectively.
The product of each row is computed as a binary tree of depth $k$.
We let $\mat P_0 \coloneq \mat M$ and, for $j \in [1, k]$, we let $\mat P_j$ denote the $2^\ell \times 2^{k-j}$ matrix defined by
\[
    \mat P_j(\vec b_1, \vec b_2) \coloneq \mat P_{j-1}(\vec b_1, 0, \vec b_2) \cdot \mat P_{j-1}(\vec b_1, 1, \vec b_2)
\]
for $\vec b_1 \in \bin^\ell$ and $\vec b_2 \in \bin^{k-j}$.
In essence, each layer of the tree pointwise-multiplies the two halves of every row of the layer below.
As such, $\mat P_k$ has a single column, namely the vector of row products.

The verifier starts from the claim that the MLE of the vector of row products evaluates to $0$ at a random point $\rho \sample \calC^\ell$, i.e. that $\til{\mat P}_k(\rho) = 0$, which by~\Cref{lem:dmsz} implies with high probability that $\mat P_k = \vec 0$.
This claim is then reduced one layer at a time, for $j = k, \dots, 1$, starting from $\vec r = \rho$ and $v = 0$.
At layer $j$, the claim $\til{\mat P}_j(\vec r) = v$ with $\vec r \in \calC^{\ell + k - j}$ is reduced one layer down by the prover and verifier engaging in a degree 3 sum-check protocol for $\sum_{(\vec b_1, \vec b_2) \in \bin^{\ell + k - j}} f(\vec b_1, \vec b_2) = v$
where
\[
    f(\vec z_1, \vec z_2) \coloneq \eq(\vec r, (\vec z_1, \vec z_2)) \cdot \til{\mat P}_{j-1}(\vec z_1, 0, \vec z_2) \cdot \til{\mat P}_{j-1}(\vec z_1, 1, \vec z_2).
\]
This sum-check instantiation ends with the verifier having to evaluate $f(\sigma_1, \sigma_2)$ for some $(\sigma_1, \sigma_2) \in \calC^\ell \times \calC^{k-j}$ defined by the sum-check protocol.
The prover sends to the verifier $v_0 \coloneq \til{\mat P}_{j-1}(\sigma_1, 0, \sigma_2)$ and $v_1 \coloneq \til{\mat P}_{j-1}(\sigma_1, 1, \sigma_2)$, who then checks that
\[
    \eq(\vec r, (\sigma_1, \sigma_2)) \cdot v_0 \cdot v_1 = s
\]
where $s$ is the final value defined by the sum-check protocol (cf.~\Cref{def:sumcheck}).
The verifier then samples $\tau \sample \calC$ and merges $v_0$ and $v_1$ into a single claim of the form $\til{\mat P}_{j-1}(\sigma_1, \tau, \sigma_2) = v_0 + \tau(v_1 - v_0)$, which is the claim of layer $j - 1$.
Since $\til{\mat P}_{j-1}$ is linear in its $(\ell + 1)$-th variable, this claim holds whenever $v_0$ and $v_1$ are correct.
Conversely, if either value is incorrect, the merged claim is false except with probability $1 / |\calC|$ over the choice of $\tau$, as two distinct linear polynomials agree on at most one point.
After $k$ layers, a single claim on the leaves of the tree (the matrix $\mat M$) remains, which is either reduced to a previous relation or to a PCS opening.
The root contributes $\ell / |\calC|$ to the soundness error by~\Cref{lem:dmsz}, and layer $j$ contributes $3(\ell + k - j) / |\calC|$ from its sum-check and $1 / |\calC|$ from the linear merge.
Thus, by a union bound, the soundness error of the vanishing product argument is of at most $\big((3k + 1)\ell + k(3k - 1)/2\big) / |\calC|$.

\paragraph{Softmax}
Let $\vec x \coloneq (x_1, \dots, x_n) \in \RR^n$.
The softmax function is defined as
\[
    \softmax(\vec x)_i \coloneq \dfrac{e^{x_i}}{\sum_{j=1}^n e^{x_j}}.
\]
The softmax is applied after every attention score computation to transform the scores of a token into weights which sum to one.
Unfortunately, its reliance on the exponential function makes it difficult to represent in arithmetic circuits.
A common strategy is to encode the exponential into a table $T$ and to use a look-up argument to index in $T$ (cf.~\Cref{ssec:args}).
However, the exponential of a 64-bit field element may not land in this field.
Prior works~\cite{sun2024zkllm,cryptoeprint:2026/1112} avoid this by exploiting the shift invariance of the softmax, i.e. the fact that $\softmax(\vec x) = \softmax(\vec x - z)$ when the same $z \in \RR$ is subtracted from every entry.
They let the prover supply $z \coloneq \ln \sum_{j} e^{x_j}$ as advice.
Doing so, every $x_i - z$ is negative and $e^{x_i - z}$ is directly the output of the softmax.
The correctness of $z$ is proven by constraining that the outputs sum to approximately one.
As such, they avoid the need to prove the division, but their softmax is only proven up to some tolerance, leaving non-zero room for a cheating prover to influence the output.
We instead shift by the maximum of the input, which can be checked exactly, and prove the normalization by our division argument exposed above.

More precisely, consider one token and the $n$ tokens it attends to, which we call its keys.
Each key holds a key vector and a value vector.
We let $\vec s \in \ZZ^n$ denote the attention scores of the token, where $s_i$ is the inner product of its query vector with the key vector of its $i$-th key, as a fixed-point number with $f_s$ fractional bits.
The prover computes $m \coloneq \max_i s_i$ and commits to it as advice.
The circuit constrains $d_i \coloneq m - s_i$ so that $\vec d$ is a vector of positive or null values.
The following two constraints are enforced to ensure the advice value $m$ is correct.
First, $m \geq s_i$ for all $i$.
Second, $m = s_i$ for at least one $i$.
The latter is enforced by the vanishing product argument described above, applied to the matrix whose rows are the vectors $\vec d$ of all tokens.
The former follows from the look-up of the exponential as follows.
The attention divides its scores by $\sqrt{\delta}$ before the softmax, with $\delta$ being the dimension of the query and key vectors.
After the shift by $m$, the $i$-th output of the softmax is a fraction whose numerator is $\exp(-d_i / (2^{f_s} \sqrt{\delta}))$ and whose denominator is the sum of these numerators over the $n$ keys.
Here, the factor $2^{f_s}$ accounts for the fractional bits of $d_i$.
We build our look-up table $T$ so that it holds the numerator, which lies in $(0, 1]$.
We represent it as a fixed-point number with $f_e$ fractional bits.
Since a table with one entry per possible value of $d_i$ would be too large, we instead index it by the high part of $d_i$ only.
We write
\[
    d_i = 2^t \cdot u_i + v_i, \quad v_i \in [0, 2^t - 1],
\]
where the prover supplies the low part $v_i$ as advice and the high part is defined as $u_i \coloneq 2^{-t} \cdot (d_i - v_i)$ over $\FF_p$.
The value $v_i$ is subjected to a range check in the range $[0, 2^t - 1]$.
The table has $2^b$ entries, where $b$ is the bit width of the largest high part which a score difference can produce, and is defined as
\[
    T_j \coloneq \left\lfloor 2^{f_e} \cdot \exp\left(-\dfrac{j \cdot 2^t}{2^{f_s} \sqrt{\delta}}\right) \right\rceil, \quad 0 \leq j < 2^b.
\]
The prover supplies $e_i \coloneq T_{u_i}$ as advice to the verifier, and a look-up enforces that $(u_i, e_i)$ is a row of $T$.
Observe that the factor $1 / \sqrt{\delta}$ and the scale of the scores are folded into the table.
As such, the scores are used as is after the matrix product, without rescaling.
Further, the look-up shows that $u_i \in [0, 2^b - 1]$.
Together with the range check on $v_i$, this makes $d_i$ an integer of $[0, 2^{b+t} - 1]$, i.e. $m \geq s_i$, provided the scores do not wrap around modulo $p$.
The static analysis of~\Cref{ssec:quantization} ensures no wrap-around.
The look-up of the exponential thus provides the first of the two facts on $m$ at no additional cost.

% TODO: Add appendix to describe that in the online phase, where fewer scores are subjected to a lookup, we prove the relation on a truncated table.

It remains to normalize.
Recall that the $e_i$ are the numerators of the softmax.
We let $E \coloneq \sum_{i=1}^n e_i$ denote their sum over the $n$ keys of the token, so that the $i$-th output of the softmax is $e_i / E$.
The attention mechanism uses these values as the weights in a weighted sum over the value vectors associated to the keys.
More precisely, let $z_{i,j}$ denote the $j$-th coordinate of the value vector of key $i$, with $f_z$ fractional bits.
The $j$-th coordinate of the attention output is $\sum_{i=1}^n (e_i / E) \cdot z_{i,j}$.
A direct approach divides every $e_i$ by $E$, which costs one division per pair of a token and a key.
Instead, since $E$ is common to all the keys, we take the weighted sum on the numerators themselves and divide once per coordinate:
\[
    a_j \coloneq \sum_{i=1}^n e_i \cdot z_{i,j}, \quad a_j = q_j \cdot E + r_j, \quad 0 \leq r_j < E.
\]
The quotient $q_j$ is then the $j$-th coordinate of the attention output.
The accumulators $a_j$ are proven by the batched matrix product of the previous section.
The quotient $q_j$ and the remainder $r_j$ are advice, proven correct by the division argument described above with dividend $a_j$ and divisor $E$.
Finally, the quotient $q_j$ is clamped to the bit width of the attention output as described in~\Cref{ssec:quantization}, which conveniently bounds it as the division argument requires.

Being paid per pair, the softmax is the most expensive relation of the offline phase for large training sets.
In contrast with~\cite{sun2024zkllm,cryptoeprint:2026/1112}, our relations introduce no tolerance.
Indeed, they determine every $e_i$, every $E$ and every $q_j$ as a single integer.
As such, together with our other exact relations, the attention cache $\kv$ is a function of the model weights and of the training set, leaving a cheating prover no freedom in the cache it commits to in the offline phase.
The soundness error of the softmax argument is at most the sum of those of the arguments it invokes, namely the vanishing product, the range check on the $v_i$, the look-up in $T$, the batched matrix product, the division and the clamp.

\paragraph{Layer normalization}
Let $\vec x \coloneq (x_1, \dots, x_n) \in \RR^n$. The layer normalization function is defined as
\[
    \layernorm(\vec x)_i \coloneq \dfrac{x_i - \mu}{\sqrt{\variance(\vec x) + \epsilon}}
\]
where $\mu$ and $\variance(\vec x)$ are respectively the mean and variance of $\vec x$.
It is applied after taking the residual sum in the previous step described above.
Similarly to the softmax function, layer normalization contains terms that are difficult to arithmetize, namely the inverse of the square root of the variance witness value.

We now give the idea behind our constraint system and details the checks later on.
We use our division gadget to constrain $\mu \coloneq \lfloor \sum_i x_i / n\rfloor$, and define $\vec c \coloneq \vec x - \mu$.
The circuit then computes $$V \coloneq \left\lfloor\frac{\sum_i c_i^2}{n}\right\rfloor + \epsilon$$
with the division gadget, where $\epsilon$ is defined as $\lfloor 10^{-5} \cdot 2^{2f} \rceil$, due to the squares of $x_i$ having $2f$ fractional bits.
Next, we need to take the square root of $V$.
Doing so without losing information is a delicate task as $V$ may be very small or very large.
To circumvent this issue, the prover supplies a fixed-size mantissa $m$ and an even scaling exponent $s$ as advice and shows that $V \approx m \cdot 2^s$.
As such, we have that $\sqrt{V} \approx \sqrt{m} \cdot 2^{s/2}$.
Lastly, the prover computes $1/\sqrt{m}$ and scales it up to $r \coloneq \lfloor 2^{31}/\sqrt{m} \rfloor$ before supplying it as circuit advice.
To check that $r$ is the correct value, the circuit checks
\begin{align*}
    & r^2 \cdot m \leq 2^{62} < (r+1)^2 \cdot m \\
    \iff & r \cdot \sqrt{m} \leq 2^{31} < (r+1) \cdot \sqrt{m} \\
    \iff & r \leq 2^{31}/\sqrt{m} < r+1 \enspace.
\end{align*}
Now, the circuit can express $\vec c/\sqrt{V}$ with $f$ fractional bits by taking $\lfloor c_i \cdot r / 2^{31 + s/2 - f}\rfloor$.

The checks used to constrain the advice values provided as part of the above method are as follows.
First, the fixed-size mantissa $m$ is range-checked to lie in $[2^{22}, 2^{24}-1]$.
The accompanying even exponent $s$ may be negative or positive: when $s > 0$, $V = 2^s \cdot m + w$ for some $w \in [0, 2^s-1]$ and $V \cdot 2^{-s} = m$ when $s$ is negative. 
The circuit cannot take the $s$-th power of two for a witness $s$, so the prover instead supplies $s$, $2^{s^+}$, $2^{s^-}$ and $2^{(s_{\max} - s)/2}$ as advice where $s^+ \coloneq \max(s,0)$, $s^- \coloneq \max(-s,0)$ and $s_{\max}$ (resp. $s_{\min}$) is defined as the largest (resp. smallest) $s$ any valid $V$ can produce.
In our implementation, we have $s_{\max} = 20$ and $s_{\min} = -16$.
A look-up constrains these advice values to fit a row of the public 19-row table
\[
    T_\mathsf{pow} \coloneq \left\{ \left(2^{-1} \cdot s,\ 2^{s^-},\ 2^{s^+},\ 2^{(s_{\max} - s)/2}\right) : s \text{ even},\ s_{\min} \leq s \leq s_{\max} \right\}.
\]
It constrains at the same time the parity of $s$.
With these exponentiations in hand, we may now constrain the mantissa $m$.
First, the circuit checks
\[
    2^{s^-} \cdot V = 2^{s^+} \cdot m + w
\]
with Hadamard products and zero-checks (cf.~\Cref{ssec:linear}).
Then, $w$ is range-checked to lie in $[0, 2^{s^+} - 1]$.
With the aforementioned range-check on $m$, the mantissa is constrained as desired.
Observe that the interval of $m$ spans a factor of four, as do two consecutive even exponents.
As such, exactly one pair $(m, s)$ is valid for a given $V$.

We now turn to constraining the reciprocal square root $r$.
Recall from the above argument that $r$ is correct when $r^2 \cdot m \leq 2^{62} < (r+1)^2 \cdot m$.
This relation is constrained in a straightforward manner, relying on range-checks over the field and handling wrap-around of negative values as in~\Cref{ssec:quantization}.
For soundness, $r$ is itself range-checked to lie in $[1, 2^{20}]$, which every honest $r$ satisfies as $m \geq 2^{22}$.
Together with $m < 2^{24}$, this keeps $r^2 \cdot m$ below $p$.

Finally, we constrain the output as follows.
Recall that the output of layer normalization is the product $c_i \cdot r$ shifted to the right by $31 + s/2 -f$ bits.
Notice that this shift depends on the advice value $s$ which may change across tokens.
We thus make every token shift by the number of bits of the largest exponent, namely $k \coloneq 31 + s_{\max}/2 - f$.
This maximal shift is compensated for by first multiplying the product $c_i \cdot r$ by $2^{(s_{\max} - s)/2}$, which is precisely the fourth entry of the table look-up from table $T_\mathsf{pow}$.
The output remains unchanged, since 
\[
    \frac{c_i \cdot r}{2^{31 + s/2 - f}} = \frac{c_i \cdot r \cdot 2^{(s_{\max} - s)/2}}{2^k}.
\]
The shift by $k$ replaces the usual rescale of~\Cref{ssec:quantization}.

DeepProve~\cite{cryptoeprint:2026/1112} also avoids proving a reciprocal square root, however they follow their softmax approach and prove the output of layer normalization up to a certain tolerance.
In contrast, our constraints determine all values as single integers, giving a cheating prover no leeway.
As with the softmax, the soundness error of layer normalization is at most the sum of those of the divisions, Hadamard products, zero-checks, range checks and look-up it invokes.
It is dominated by its range checks, whose soundness errors are linear in the number of normalized values.

\paragraph{GELU}
The Gaussian Error Linear Unit (GELU) function is a widely used activation function defined as
\[
    \gelu(x) \coloneq \dfrac{x}{2} \cdot \left(1+\erf\left(\frac{x}{\sqrt{2}}\right) \right)
\]
where $\erf$ denotes the error function.
In our architecture, it appears in every MLP step, that is in every attention block and at the residual MLP of the TACO compressor (cf.~\Cref{ssec:tfms}).
In MLPs, the GELU function is applied to every hidden value.
It is the simplest non-linear operation to constrain, consisting in a simple look-up argument.
Indeed, for an input $x$, the prover computes $y =  \lfloor 2^f \cdot \gelu(x / 2^f) \rceil$ with $f$ fractional bits (in our implementation, $f=12$) and supplies $y$ as advice.
The circuit then checks that $(x, y)$ is a row of the table
$T_j \coloneq \lfloor 2^f \cdot \gelu(j / 2^f) \rceil$ for $-2^{19} \leq j < 2^{19}$, i.e. $2^{20}$ entries covering the reals in $[-128, 128)$.
This range is sufficient, as the inputs come from a linear layer and are clamped to at most 19 signed bits.
The soundness error of the GELU is thus that of a single look-up of pairs in a table of $2^{20}$ rows (cf.~\Cref{ssec:args}).

\subsection{Putting everything together}
We describe in this section how the components exposed in the previous section are tied together to yield our proof system for our model.
We aim at providing an intuitive understanding of our protocol and refer the reader to our open-source implementation\footnote{\implemurl} for more details.

At a very high level, the verifier follows a GKR-style~\cite{10.1145/2699436} backward walk over a graph of tensor operations, where tensors contain values of the computation trace.
During this walk, the verifier maintains and reduces claims on the tensors of the computation, i.e. statements of the form
\[
    \til{\vec T}(\vec r) = v
\]
where $\til{\vec T}$ is the multilinear extension of a tensor containing values of the computation trace, $\vec r$ is an evaluation point and $v$ is a value.
Every argument of~\Cref{ssec:linear,ssec:nonlinear} ends in such claims on the tensors it involves.
Claims on committed tensors are proven correct by a PCS opening, whereas claims on other tensors are further reduced to previous layers of the GKR graph.

More precisely, the prover supplies a claimed model output, i.e., a sequence of logits, and a commitment to all the advice values of the previous sections.
Committing to the advice before any challenge is sampled ensures that all the arguments below relate to the same advice values, binding the prover to those values.
The verifier then proceeds to verify that the vector of logits is indeed the output of the output MLP $\operatorname{MLP}_{\mathrm{out}}$ of the TACO predictor.
To do so, it evaluates the multilinear extension of the logits at a random point, which yields the first claim of the walk.
As the MLP is comprised of two linear layers surrounding GELU activations, the verification starts at the last linear layer.
The clamp and the rescaling of this layer are argued correct with respect to their advice values (cf.~\Cref{ssec:quantization}), which reduces to a claim on the accumulator of the layer.
The matrix product argument (cf.~\Cref{ssec:linear}) then reduces the claim on the accumulator to two claims, one on the weight matrix and one on the outputs of the GELU activations.
The former is settled by an opening of $C_\calM$, the commitment to the model weights.
The latter is settled by an opening of the commitment to the advice, as the outputs of the GELU are advice values.

The verifier continues the graph walk to the GELU look-up argument (cf.~\Cref{ssec:nonlinear}), which certifies that each GELU output is correctly paired with its appropriate input according to the GELU table.
The GELU table look-up reduces to one claim on the inputs and one claim on the outputs, both at the same random point.
The claim on the outputs is again settled by an opening.
As the inputs of the GELU follow from the first linear layer of the MLP, they are not committed and their claim is reduced through the matrix product argument down to a claim on the input of $\operatorname{MLP}_{\mathrm{out}}$.

The same pattern repeats across the whole model: each non-linear relation takes its outputs as committed advice and leaves claims on its inputs, which the linear arguments carry backward until they reach committed tensors.
When several claims target the same uncommitted tensor, they are first merged into a single claim by a random linear combination and a sum-check.
For a tensor of $2^\nu$ entries, this merge has a soundness error of $(2\nu + 1)/|\calC|$, namely $1/|\calC|$ for the random linear combination, whose coefficients are sampled independently, and $2\nu/|\calC|$ for its sum-check of degree 2.
The walk ends once every remaining claim is on a committed tensor, i.e., the advice, the model weights, the attention cache or the queries.
The claims relating to the latter are checked by the verifier itself, as the queries are public.
The rest of the claims are proven correct by PCS openings, which are deferred to the end of the protocol and batched together.

The offline phase is proven in the same manner, with the difference that its output, the attention cache, is not public.
Instead of evaluating the output itself, the verifier is shown by a zero-check (cf.~\Cref{ssec:linear}) that the tensor underlying $C_\kv$ equals the keys and values the model computes.

\paragraph{Soundness}
Informally, the soundness of our protocol follows from that of its components.
Every argument of the walk reduces a false claim to true ones with probability at most its soundness error.
A prover who supplies a wrong vector of $2^\nu$ logits starts the walk from a false claim, except with probability $\nu/|\calC|$ over the choice of the evaluation point by~\Cref{lem:dmsz}.
By a union bound, the walk then ends in a false claim on the queries or on a committed tensor, except with probability at most the sum of the soundness errors of the arguments it invokes.
The verifier rejects the former by itself.
The latter is rejected by the PCS opening, as the commitments bind the prover to the weights, the cache and the advice before any challenge is sampled.
Further, recall from~\Cref{ssec:quantization,ssec:nonlinear} that our relations uniquely determine every advice value.
As such, an accepted output is the exact output of the quantized model on the committed weights, the committed cache and the queries, except with negligible soundness error.

\section{Proof of In-Context Learning}
\label{sec:poicl}

The notion of Proof of Learning (PoL) was introduced
in~\cite{jia2021proof} and has since motivated several lines of research on the verifiability of machine learning processes (see \Cref{sec:related} for a discussion of prior work). While these approaches share the goal of providing evidence about how a model was obtained or used, they differ in the statements they establish and in their security guarantees. In this section, we discuss how these ideas extend to in-context learning (ICL). We first contrast the original PoL setting with cryptographic proofs of training. We then introduce a notion of Proof of In-Context Learning (PoICL) and discuss the guarantees provided by our protocol and their potential applications.

\paragraph{Proofs of Learning.}

In the original PoL setting, a model trainer records information about the training process, such as intermediate model checkpoints and the data used for selected updates. A verifier can then replay parts of the recorded computation to assess whether the final model is consistent with the claimed training process. Such proofs aim, in particular, to provide evidence that the trainer expended the computational effort required to obtain the model. This evidence can also support model ownership claims, for instance when several parties claim to have trained the same model~\cite{jia2021proof}. However, checking only selected portions of a training transcript does not, by itself, provide a cryptographic guarantee that the entire training process was executed as claimed. Several works have studied the security of PoL and demonstrated attacks against proposed verification procedures \cite{thudi2022necessity,fang2023proof,liu2024false}.

\paragraph{Cryptographic Proofs of Training.}

Cryptographic proofs of training instead aim to establish that a model was obtained by executing a specified training algorithm on a specified dataset. For instance, Garg et al.~\cite{10.1145/3576915.3623202} introduce zero-knowledge proofs of training and instantiate their approach for logistic regression trained with gradient descent. Abbaszadeh et al.~\cite{DBLP:conf/ccs/AbbaszadehPK024} subsequently develop proofs of training for deep neural networks. At a high level, such a proof can link an output model to an initial model, a dataset, and a prescribed training procedure. When combined with suitable commitments, it can provide assurance that the resulting model was trained using the committed data and algorithm, while a zero-knowledge proof can, up to some extent, protect the confidentiality of the model and training data. These guarantees concern a training process that produces model parameters. In particular, a proof of training may establish properties of the procedure used to obtain a model, whereas a proof of correct inference establishes that a prediction was computed using a specified model.

\paragraph{Cryptographic Proofs of In-Context Learning.}

In-context learning differs from the training setting above. A pretrained model adapts to a task using examples supplied as part of its input, without necessarily updating its parameters. Let $M$ denote a model with fixed parameters, $D$ a context containing examples for a task, and $q$ a query. We write the resulting prediction as
\[
    r = F_M(D,q).
\]

We use the term \emph{Proof of In-Context Learning} (PoICL) for a proof that a prediction was computed by a specified in-context learning procedure using a specified model and context. More precisely, when $M$ and $D$ are committed, a PoICL establishes that the prediction is consistent with the values underlying these commitments and with the prescribed computation. This definition can be viewed as a specialization of verifiable inference in which the context is explicitly identified and bound to the prediction. For instance, a proof of correct execution of a language model on a committed prompt containing examples can also be interpreted as a PoICL with respect to that prompt. The minimal requirement is therefore not a particular model architecture, but the ability to identify the model, the context, and the query in the statement being proved.  More generally, this binding can be established through a chain of verifiable computations that transform the original context into intermediate representations, such as an attention cache, used for inference. These transformations may themselves depend on the model parameters. By proving the correctness of each transformation and of the final inference, and by consistently linking the corresponding commitments, the resulting chain of proofs binds the prediction to the original model and context. A PoICL does not, by itself, establish that the model learned a particular relationship from the context, that every context element influenced the prediction, or that the prediction is accurate. Finally, unlike a proof that provides evidence about the training process, a PoICL does not establish how the committed model parameters were obtained and therefore does not, by itself, support the same kind of model ownership claim. Its guarantee is independent of whether pretraining used synthetic or real data: it concerns the use of the resulting model with a particular context. For example, TabPFN is pretrained on synthetic tasks, whereas other foundation models may be pretrained or fine-tuned on real data. In either case, claims about the pretraining process or its data require additional evidence linked to the same model commitment.

\paragraph{PoICL from our two-phase protocol.}

Our protocol provides a PoICL for TFM predictions through the composition of its offline and online phases. Recall from~\Cref{sec:protocol} that the model parameters $M$ are committed once per model checkpoint. For each context $D$, the offline phase computes an attention cache $\mathsf{KV}$ and produces a proof that the cache was correctly derived from $D$ and $M$. The prover commits to both $D$ and $\mathsf{KV}$. In the online phase, each prediction is accompanied by a proof that it was computed using the committed model and the previously accepted cache. Consequently, provided that the proofs verify against the same commitments, the prediction is linked to the committed model and context through the committed cache. 
This separation makes the context-dependent computation reusable: the offline proof can be verified once for a given model and context, while the resulting cache can subsequently be used to prove multiple predictions. A proof of inference could instead establish correctness for each complete context-query input separately, without exposing this reusable structure.

%This separation makes the context-dependent computation reusable: the offline proof can be verified once for a given model and context, while the cache can subsequently be used to prove multiple predictions. In contrast, a proof of an individual language-model inference over a complete prompt need not expose or reuse such a separately committed context-dependent state. Both can establish correctness with respect to a context, but their structure and efficiency guarantees may differ. The resulting statement concerns the computation represented by our proof system, including its quantization and other specified approximations. It does not automatically establish equivalence with an implementation using different numerical representations.

\paragraph{Consistency across predictions and auditability.} The commitments also allow a verifier to link predictions made at different times to the same model and context. In particular, if two accepted online proofs refer to the same model and cache commitments, and the offline proof links that cache to a context commitment, then both predictions are consistent with the same committed model and context. This property can support an audit-before-deployment workflow, as explored in prior work on verifiable model evaluations and fairness auditing~\cite{south2024verifiable,pmlr-v235-yadav24a}. In our setting, an auditor could first evaluate a set of predictions against a chosen criterion, such as a fairness metric, and record the model and context commitments associated with the audit. A subsequent prediction proof could then establish that a decision was computed using the same committed model and context as those used in the audit. For example, in a loan application setting, this would allow an applicant or an auditor to verify that the system used for a decision is the same system that was previously audited. This does not, on its own, prove that the individual decision is fair or that an empirical fairness property generalizes beyond the audit dataset. It establishes that the audited computation and the computation used for the decision are linked to the same committed values. Such a workflow additionally requires the audit certificate and subsequent proofs to refer to the same authenticated commitments and to the same relevant computation, including preprocessing and any decision rule applied to the model output. 
The same property can also support counterfactual explanations requested after a decision. For example, an applicant whose loan was denied may ask whether a modified application would have been accepted. By verifying both prediction proofs against the same model and context commitments, the applicant can check that the original and counterfactual predictions were produced using the same system. This prevents the provider from switching to a different model or context when answering the counterfactual query. The proofs establish the correctness of the two predictions, but do not by themselves guarantee that the proposed modification is minimal, feasible, or otherwise appropriate.

\paragraph{Context policies.}
A PoICL may also be combined with a separate proof that the committed context satisfies a specified policy. For example, given a designated data item $d^\star$, a prover could establish that
\[
    d^\star \notin D.
\]
Proofs of data non-membership have been studied in the context of verifiable training and machine unlearning~\cite{sun2023pot,sun2023zkdlefficientzeroknowledgeproofs,eisenhofer2025verifiableprovablysecuremachine}. If this non-membership proof and the offline proof refer to the same context commitment, and an online prediction is linked to the resulting cache, the verifier can conclude that the prediction was computed using a context that excludes $d^\star$. More generally, the policy could require the context to exclude a specified set of records or to contain only records from authorized sources. Establishing such properties requires additional mechanisms for proving the policy and, when relevant, authenticating the provenance of the records; these guarantees do not follow from our inference protocol alone. The scope of an exclusion claim depends on how data items are represented. For example, excluding a particular document identified by its hash does not necessarily exclude excerpts, modified versions, or derived information. Moreover, excluding a record from the in-context dataset does not establish that it was absent from the data used to pretrain the model.

\section{Experimental analysis}
\label{sec:experiments}
In this section we measure the accuracy of our quantized model, and the concrete costs of both phases of the protocol.

\paragraph{Accuracy.}
Our protocol proves an integer model obtained by quantizing TACO to fixed-point arithmetic.
We measure the effect of quantization by comparing our integer model to TACO in floating point, and we evaluate the effect of TACO-style compression by comparing both to TabPFN v2 over floating-point.
We evaluate on the 26 TabArena datasets~\cite{erickson2026tabarena} on which TACO is evaluated~\cite{zabergja2026endtoend}, using the three cross-validation folds that TabArena defines for each dataset.
Each fold trains on two thirds of the rows and tests on the remaining third, yielding training sets of 498 to 8,456 rows.
All models take the same inputs and are run without ensembling.
Two datasets of more than 8,192 training rows are compressed in two chunks.
\Cref{tab:accuracy} gives the accuracy and the ROC-AUC of the three models, averaged over the datasets, at compression rates of 1\%, 4\% and 16\%.

\begin{table}[t]
\caption{Mean accuracy and ROC-AUC over the 26 TabArena datasets, for TabPFN v2 and, as a function of the compression rate, for TACO in floating point and for our quantized model.}
\label{tab:accuracy}
\begin{tabular}{lcccc}
\toprule
& \multicolumn{2}{c}{Accuracy (\%)} & \multicolumn{2}{c}{ROC-AUC} \\
\cmidrule(lr){2-3} \cmidrule(lr){4-5}
Rate & TACO & Ours & TACO & Ours \\
\midrule
1\% & 84.87 & 84.85 & 0.847 & 0.847 \\
4\% & 85.14 & 85.10 & 0.851 & 0.851 \\
16\% & 85.29 & 85.27 & 0.852 & 0.853 \\
\midrule
TabPFN v2 & \multicolumn{2}{c}{86.68} & \multicolumn{2}{c}{0.863} \\
\bottomrule
\end{tabular}
\end{table}

The results are presented in~\Cref{tab:accuracy}, which shows that quantization comes at a negligible cost in accuracy.
Our model predicts the same class as its floating-point counterpart on 99.98\% of the test rows at every rate and the two differ by at most 0.04 points of mean accuracy.
The gap to TabPFN v2 thus comes from TACO itself and not from quantization.
At a rate of 1\%, TACO is 1.8 points of accuracy and 0.016 of ROC-AUC below TabPFN v2.
This ROC-AUC gap is larger than the gap of 0.011 reported in TACO on these datasets, as we run every model on a single forward pass without ensembling and a simpler preprocessing.

\paragraph{Performance.}
Our implementation is written in Rust and targets 100 bits of security per round of the argument.
We perform our experiments on machines of two AMD EPYC 9654 processors (192 cores) and 768 GB of memory each, on the PhishingWebsites dataset (30 features) at a compression rate of 1\%~\cite{vrbanvcivc2020datasets}.
The offline phase is split into 14 proofs, one per attention block of the compressor, one for the compressed rows and one for the cache of the predictor.
These are generated in parallel over one or several machines, and we report the wall-clock time of the phase along with the total number of CPU cores it runs on.
The online phase proves the prediction of one test row on 16 threads of a single machine.
Every proof we time is accepted by the verifier, which we run on a single thread and which holds the commitments to the model and to the training set.
\Cref{tab:offline,tab:online} give the proving time, the proof size and the verification time of the offline and online phases, respectively, as a function of the context length.

\begin{table}[t]
\caption{Cost of the offline phase as a function of the number of training rows $N$ and compressed rows $K$. The proving time is the wall-clock time on the given number of CPU cores. The verifier runs on a single thread.}
\label{tab:offline}
\begin{tabular}{rrrrrr}
\toprule
$N$ & $K$ & \#Cores & Prove (s) & Proof (MB) & Verify (s) \\
\midrule
1024 & 11 & 192 & 94 & 44 & 4.1 \\
2048 & 21 & 384 & 103 & 64 & 4.8 \\
4096 & 41 & 384 & 260 & 126 & 6.2 \\
8192 & 82 & 1152 & 721 & 330 & 9.2 \\
\bottomrule
\end{tabular}
\end{table}

\begin{table}[t]
\caption{Cost of the online phase for one test row, as a function of the number of training rows $N$ and of compressed rows $K$. The prover runs on 16 threads and the verifier on a single thread.}
\label{tab:online}
\begin{tabular}{rrrrr}
\toprule
$N$ & $K$ & Prove (s) & Proof (MB) & Verify (s) \\
\midrule
1024 & 11 & 1.64 & 1.54 & 0.17 \\
2048 & 21 & 1.63 & 1.57 & 0.18 \\
4096 & 41 & 1.60 & 1.58 & 0.18 \\
8192 & 82 & 1.62 & 1.60 & 0.18 \\
\bottomrule
\end{tabular}
\end{table}

We observe that the cost of the online phase does not depend on the context length.
A prediction is proven in about 1.6 seconds, and its proof is of 1.5 to 1.6 MB and is verified in 0.17 to 0.18 seconds.
Batching 8 test rows into one proof brings these costs down to about 1 second and 0.9 MB per row.
The offline phase carries the quadratic attention work over the training rows.
As such, it grows from 94 seconds on 192 cores at $N = 1024$ to about 12 minutes on 1,152 cores at $N = 8192$.
Its proofs are verified in 4.1 to 9.2 seconds on a single thread, and in 0.8 to 1.2 seconds on 32 threads.
As scale, our protocol is limited by memory: at $N = 8192$, the proof of a single compressor block takes more than 200 GB.
This is due to the quadratic attention work of the offline phase, inherited by the two-dimensional attention architecture of TabPFN v2 and TACO.

\section{Related works}
\label{sec:related}

\subsection{Verifiable ML} Verifiable ML, proving the correct execution of ML models\footnote{Verifiable ML is often (mis)called ``zkML'', although existing constructions do not necessarily provide zero-knowledge guarantees.} has been the subject of several prior works, from proving small models such as Convolutional Neural Networks (CNNs) up to Large Language Models (LLMs).
In a first line of works, SafetyNets~\cite{ghodsi2017safetynets}, vCNN~\cite{10.1109/TDSC.2023.3348760}, zkCNN~\cite{10.1145/3460120.3485379} and Kang et al.~\cite{kang2023scaling} pave the way by successfully applying SNARKs to CNNs.

With the popularization of transformer-based ML models came verifiable ML efforts focused on transformer architectures~\cite{10.1145/3627703.3650088,ganescu2024trust,sun2024zkllm,qu2025zkgpt,cryptoeprint:2025/535,chen2025zktorch,cryptoeprint:2026/1112,wang2026nanozk,benno2026jolt}. 
In only a few years, this line of work has taken proofs of correct LLM execution from $0.001$ token/second for an 1M model~\cite{DBLP:journals/corr/abs-2402-02675}, to $0.2$ tokens/second~\cite{sash} for a 8B model, and finally to $3$ tokens/second for models in the hundreds of millions of parameters~\cite{cryptoeprint:2026/1112}.
More recently, FlashProve~\cite{flashprove2026} reports about $110$ tokens/second on one GPU for a model of 400 billion parameters.
Naturally, since TFMs are transformer-based, our work inherits several techniques brought forward by this line of work.
However, no prior work considers the TFM setting, which are among the strongest modern predictor systems over tabular data.

\paragraph{Comparison with tree-based prior work}
In a separate line of work, zero-knowledge proofs of correct training and inference of tree-based approaches have also appeared~\cite{10.1145/3658644.3690318,melissaris2026zkboost,10.1145/3830454.3846711}.
While tree-based approaches have their merits, evidence has shown that TFMs outclass such models on small to medium sized datasets~\cite{jager2026tabpfn,erickson2026tabarena}, which we target.
However, decision trees are known to perform better than the state of the art TFMs in larger datasets regimes (i.e., $>1$M rows)~\cite{jager2026tabpfn,erickson2026tabarena}.
Unfortunately, the work closest to ours in spirit~\cite{10.1145/3830454.3846711} only measures their prototype up to $4{,}096$ training rows.
\Cref{tab:terrae} compares our implementation against that of Terrae~\cite{10.1145/3830454.3846711} on the Dry Bean dataset~\cite{koklu2020multiclass}, using their reported numbers.
On this small task, their prototype outperforms ours in proof size and verification time.
Its proof of inference finishes in $160$s for a batch of $1{,}024$ rows, i.e. $0.16$s per row once amortized, against $1.69$s for a single row in our case.
In contrast, our offline phase is about $8\times$ faster than their proof of training in wall-clock time.
Admittedly, our implementation is parallelized while theirs is single-threaded.
Notwithstanding this, due to the small forest size supported by Terrae, our quantized model exhibits better accuracy at a context compression rate of only 4\%.
For larger training sets, i.e. where tree-based approaches dominate, Terrae does not report accuracy measures.

\begin{table*}[t]
\caption{Comparison with Terrae~\cite{10.1145/3830454.3846711} at $1{,}024$ training rows on the Dry Bean dataset~\cite{koklu2020multiclass}.
The first row contains measurements reported by Terrae.
Our costs and accuracy are measured on Dry Bean (16 features) at a compression rate of 4\%.
The accuracy of Terrae is the one it reports verbatim.}
\label{tab:terrae}
\begin{tabular}{lccccccc}
\toprule
& \multicolumn{3}{c}{Training / offline phase} & \multicolumn{3}{c}{Inference / online phase} & \\
\cmidrule(lr){2-4} \cmidrule(lr){5-7}
& Prove (s) & Proof & Verify (s) & Prove (s) & Proof & Verify (s) & Accuracy (\%) \\
\midrule
Terrae & 754 & \textbf{31 KiB} & \textbf{0.45} & \textbf{0.16} & \textbf{4.25 KiB} & \textbf{0.075} & 88.93 \\
Ours & \textbf{90} & 44 MB & 4.7 & 1.69 & 1.75 MB & 0.21 & \textbf{91.58} \\
\bottomrule
\end{tabular}
\end{table*}

\paragraph{Comparison with transformer-based prior work}
To offer a meaningful comparison with our work, we thus take the verifiable LLM work exhibiting the best performances in terms of tokens per second, FlashProve, and use the folktexts~\cite{Cruz_Evaluating_language_models_2024} tool set to measure its performance against our prototype.
FlashProve proves correct next token prediction of Llama 4 Maverick on a window of 1,024 tokens.
folktexts turns rows of five binary classification tasks, built from the American Community Survey (ACS), into text suitable to give as input to a LLM.
More precisely, a prompt describes survey respondents feature by feature and asks a question with two choices.
The prediction of the LLM is the prompt's next token.
As such, one FlashProve proof states one prediction, as does one proof of our online phase.

We evaluate both models on the same 2,000 test rows of each task.
Our model is given $N$ training rows as its context, at a compression rate of 1\%, and we report the mean over three context samples.
The LLM is given each test row as a folktexts prompt, either alone (zero-shot) or preceded by training rows and their answers (few-shot).
These examples are drawn at random among the 1,024 rows of one of our contexts, and we include as many of them as fits in the context window of FlashProve, i.e., 2 to 5 depending on the task.
We do not run the prover of FlashProve.
We instead measure the accuracy of Maverick in floating point, on the 4-bit weights on which FlashProve is timed, and we refer to the computational costs reported by FlashProve.
The integer model which FlashProve proves may thus answer differently on some rows.

\begin{table}[t]
\caption{Accuracy (\%) on the 2,000 test rows of the ACS tasks of folktexts~\cite{Cruz_Evaluating_language_models_2024}, for Llama 4 Maverick within the 1,024-token window of FlashProve and for our model with $N$ training rows. The number of examples of a few-shot prompt is in parentheses. ``Majority'' is the trivial method outputting the modal class of the test set.}
\label{tab:folktexts}
\setlength{\tabcolsep}{3.5pt}
\begin{tabular}{lccccc}
\toprule
& & \multicolumn{2}{c}{FlashProve (Maverick)} & \multicolumn{2}{c}{Ours} \\
\cmidrule(lr){3-4} \cmidrule(lr){5-6}
Task & Majority & Zero-shot & Few-shot & $1024$ & $8192$ \\
\midrule
Income & 62.70 & 75.85 & 77.60 (5) & 77.25 & 77.95 \\
Employment & 53.65 & 56.10 & 78.10 (3) & 81.28 & 82.38 \\
PublicCoverage & 70.45 & 60.70 & 60.85 (2) & 76.37 & 77.95 \\
TravelTime & 55.80 & 55.80 & 66.60 (2) & 59.38 & 61.80 \\
Mobility & 74.75 & 29.05 & 51.90 (2) & 74.53 & 75.68 \\
\bottomrule
\end{tabular}
\end{table}

\Cref{tab:folktexts} gives the accuracy of both models and the accucary of the baseline predicting the majority class.
We observe that the few examples which fit in the window are not enough for the LLM to perform appropriately on three of the five tasks.
It is 3 to 4 points below our model on Employment, and it stays below the majority class on PublicCoverage and Mobility.
On Income, the two models are within one point of each other.
On TravelTime however, the LLM is ahead of our model by 5 to 7 points.
Without examples, its next token is not an answer key on 23\% of the rows of Mobility and on 9\% of those of Employment.
Finally, on Mobility, our model is itself within one point of the majority class at both context sizes, despite one feature being omitted due to fixed-point representation issues.
The difference in accuracy between Maverick and our model may be explained by the mismatch in context size.
Indeed, the context window of FlashProve contains at most five training rows, whereas we test our model on 1,024 and 8,192 training rows.
Note that the FlashProve architecture does not permit linking several proofs to increase the context size. 
In contrast, our offline phase commits to the compressed context once, and every proof of the online phase refers to this commitment.

In terms of costs, FlashProve proves one window in 58.8 seconds, or in 9.2 seconds per window in batches of 24, on one H100 GPU and 24 CPU cores.
Its proof is of 18.8 MB and is verified in about 21 seconds on one thread.
On ACSIncome (10 features) and ACSPublicCoverage (19 features) at $N = 1024$, our online phase proves a prediction in 1.2 to 1.6 seconds on 16 CPU threads, or in 0.7 to 1.0 seconds per row in batches of 8.
Its proof is of 1.6 to 1.9 MB and is verified in about 0.2 seconds.
As such, a prediction is proven 35 to 50 times faster by our protocol, or 9 to 14 times faster in batches, and its proof is 10 to 12 times smaller and verified about 100 times faster.
Furthermore, the offline phase of FlashProve consists in committing to the model weights, once, in about 39 minutes.
Our offline phase is run once per training set, and takes 53 seconds on ACSIncome and 83 seconds on ACSPublicCoverage on 192 CPU cores.
This is less than the 94 seconds of \Cref{tab:offline}, which are measured on the 30 features of PhishingWebsites~\cite{vrbanvcivc2020datasets}.
Admittedly, FlashProve provides zero-knowledge proofs while ours aren't hiding.

\subsection{Proof of Learning.}

Jia et al.~\cite{jia2021proof} introduced Proof of Learning (PoL)
to provide evidence that a model was obtained through a claimed
training process. Their approach records a training transcript,
including intermediate model checkpoints, and allows a verifier
to check selected portions of the computation. Its security
against forgery relies on assumptions about the cost of producing
a convincing transcript without performing the claimed training.
Subsequent work has studied these assumptions and demonstrated
attacks against PoL verification procedures
\cite{thudi2022necessity,fang2023proof,liu2024false}.

Cryptographic proofs of training instead aim to provide formal
guarantees that a committed model was obtained by executing a
specified training procedure on a committed dataset. Garg et
al.~\cite{10.1145/3576915.3623202} formalize zero-knowledge
proofs of training and implement a protocol for logistic
regression trained using mini-batch gradient descent.
Abbaszadeh et al.~\cite{DBLP:conf/ccs/AbbaszadehPK024} extend
this line of work to deep neural networks, using an optimized
proof system for gradient-descent iterations and recursive proof
composition. Despite these advances, proving training remains
computationally expensive, particularly for large models and
long training runs.

Later works adapt the concept of cryptographic proofs to tree-based approaches to classification~\cite{10.1145/3658644.3690318,melissaris2026zkboost,10.1145/3830454.3846711}.

Related work also considers properties of a model or its
training process, rather than only the correctness of training.
For example, Confidential-PROFITT
\cite{shamsabadi2022confidential} provides a confidential proof
that a committed decision tree was trained on committed data
using a specified fairness-aware procedure. Its certificate
also includes information about the fairness parameter and
fairness metrics on the training data. Such a guarantee concerns
the specified training procedure and data; it does not by itself
establish fairness for every individual or population.

Our work considers verifiability in the setting of in-context
learning. In this setting, a pretrained model adapts its
predictions to a task using a context supplied at inference
time, without necessarily updating its parameters. We study how
proofs of correct inference can establish that predictions are
linked to a committed model and context, and how these
commitments can support guarantees across multiple predictions.
We leave an in-depth comparison with works considering gradient boosted decision trees such as~\cite{10.1145/3830454.3846711} as future work.

\section{Conclusion}
In this work, we have presented the first protocol for verifiable predictions of Tabular Foundation Models using a new co-designed fixed-point quantization of TACO and a SNARK proving its correct execution.
Exploiting the attention cache, our protocol is separated in an offline phase run once per training set and an online phase run once per query batch.
Using our Rust prototype, we show that a prediction is proven in about 1.6 seconds, with a proof of 1.5 to 1.6 MB verified in 0.17 to 0.18 seconds, for training sets of 1{,}024 to 8{,}192 rows.
Further, the proof of the offline yields a Proof of In-Context Learning, which binds a committed attention cache to a committed model and a committed training set.

The context compression and robustness to quantization are two factors upon which our construction relies for efficiency and accurary.
More precisely, our quantized model predicts the same class as its floating-point counterpart on 99.98\% of the test rows, so the gap of 1.8 points of accuracy to TabPFN v2 at a compression rate of 1\% comes from the compressor and not from our quantization.
Similarly, our offline phase is limited by the quadratic attention work which TACO inherits from TabPFN v2.
Lastly, robustness to quantization would allow for a more agressive quantization, which would in turn simplify the proof system.
As such, we expect progress on context compression and quantization to carry over to verifiable TFMs, in accuracy as well as in efficiency at scale.
We leave zero-knowledge, updatable contexts and larger training sets as future work.

\bibliographystyle{ACM-Reference-Format}
\bibliography{local.bib}

\end{document}

%% file: figures/overview.tex
% High-level overview of the protocol: pretraining, in-context learning (offline, TACO compressor),
% online queries (TACO predictor).
% Requires TikZ libraries: arrows.meta, calc, shapes.geometric, decorations.pathreplacing, calligraphy.
\definecolor{ovPre}{RGB}{58,104,168}
\definecolor{ovOff}{RGB}{205,110,30}
\definecolor{ovOn}{RGB}{35,135,90}
\definecolor{ovCom}{RGB}{95,75,140}
\definecolor{ovPrf}{RGB}{185,40,60}
\colorlet{ovDum}{black!18}
\begin{tikzpicture}[
    x=1cm, y=1cm, font=\footnotesize,
    >={Stealth[length=4pt,width=3.5pt]},
    panel/.style={draw=#1!55, fill=#1!5, rounded corners=4pt, line width=0.6pt},
    ptitle/.style={font=\small\bfseries, text=#1!80!black, anchor=north},
    psub/.style={font=\scriptsize\itshape, text=black!65, anchor=north},
    gridcell/.style={draw=black!55, fill=white, minimum size=#1, inner sep=0pt, outer sep=0pt, line width=0.4pt},
    flow/.style={->, line width=0.7pt, black!70},
    attn/.style={-{Stealth[length=3pt,width=2.6pt]}, line width=0.5pt, black!85, shorten <=0.5pt, shorten >=0.5pt},
    combox/.style={draw=ovCom, fill=ovCom!10, rounded corners=2pt, inner sep=2.5pt,
                   minimum height=0.48cm},
    prf/.style={fill=ovPrf, text=white, rounded corners=2pt, inner sep=2.5pt, minimum height=0.48cm},
    wrt/.style={font=\scriptsize, text=black!65, anchor=north west},
    lock/.pic={
        \draw[line width=0.8pt, ovCom] (-0.065,0.0) -- (-0.065,0.07)
            arc[start angle=180, end angle=0, radius=0.065] -- (0.065,0.0);
        \fill[ovCom, rounded corners=0.6pt] (-0.1,-0.11) rectangle (0.1,0.03);
    },
    nn/.pic={
        \foreach \i/\n in {0/3,1/4,2/3}{
            \foreach \j in {1,...,\n}{
                \coordinate (-n\i\j) at (\i*0.3, {(\j-(\n+1)/2)*0.2});
            }
        }
        \foreach \j in {1,2,3}{\foreach \k in {1,...,4}{
            \draw[black!35, line width=0.3pt] (-n0\j) -- (-n1\k);
            \draw[black!35, line width=0.3pt] (-n1\k) -- (-n2\j);
        }}
        \foreach \i/\n in {0/3,1/4,2/3}{\foreach \j in {1,...,\n}{
            \fill[draw=black!70, fill=white, line width=0.4pt] (-n\i\j) circle (0.055);
        }}
    },
]

% A grid of cells: \ovgrid{name}{top-left}{rows}{cols}{cell size in cm}.
% Individual cells are styled with "c <row>-<col>/.style" keys set in an enclosing scope.
\newcommand{\ovgrid}[5]{%
    \foreach \r in {1,...,#3}{\foreach \c in {1,...,#4}{
        \node[gridcell=#5cm, c \r-\c/.try] (#1-\r-\c)
            at ($(#2)+({(\c-0.5)*#5}, {-(\r-0.5)*#5})$) {};
    }}}
% Commitment: padlock + label. \ovcom{name}{position}{label}
\newcommand{\ovcom}[3]{%
    \node[combox] (#1) at (#2) {\hspace{0.24cm}#3};
    \pic at ($(#1.west)+(0.17,0.01)$) {lock};}

% ------------------------------------------------------------------ panels
\def\ptop{5.65}
\draw[panel=ovPre] (0,0) rectangle (2.6,\ptop);
\draw[panel=ovOff] (2.8,0) rectangle (11.55,\ptop);
\draw[panel=ovOn]  (11.75,0) rectangle (17.6,\ptop);

\node[ptitle=ovPre] at (1.3,\ptop-0.1) {1. Pretraining};
\node[psub]         at (1.3,\ptop-0.47) {once per model};
\node[ptitle=ovOff] at (7.175,\ptop-0.1) {2. In-context learning (offline)};
\node[psub]         at (7.175,\ptop-0.47) {once per training set};
\node[ptitle=ovOn]  at (14.675,\ptop-0.1) {3. Online queries};
\node[psub]         at (14.675,\ptop-0.47) {once per query batch};

% ------------------------------------------------------------------ 1. pretraining
\begin{scope}[c 1-1/.style={fill=ovPre!25}, c 2-2/.style={fill=ovPre!25}, c 3-3/.style={fill=ovPre!25}]
    \foreach \k in {2,1,0}{
        \begin{scope}[shift={(\k*0.14,-\k*0.14)}]
            \ovgrid{syn\k}{0.78,4.6}{3}{3}{0.24}
        \end{scope}
    }
\end{scope}
\node[font=\scriptsize] (synlbl) at (1.3,3.3) {synthetic datasets};

\node[draw=ovPre, fill=white, rounded corners=2pt, minimum width=1.85cm, minimum height=1.15cm] (model) at (1.3,1.95) {};
\pic at ($(model.center)+(-0.3,0.12)$) {nn};
\node[anchor=south] at (model.south) {TabPFN $\calM$};
\draw[flow] (synlbl.south) -- (model.north);

\ovcom{cM}{1.3,0.8}{$C_\calM$}
\draw[flow] (model.south) -- (cM.north);

% ------------------------------------------------------------------ 2. in-context learning
% training set D (5 rows) with K dummy rows appended (2 rows); y = 3.57 lies between rows 4 and 5
\def\ds{0.26}
\begin{scope}[c 1-3/.style={fill=ovOff!15}, c 2-3/.style={fill=ovOff!15}, c 3-3/.style={fill=ovOff!15},
              c 4-3/.style={fill=ovOff!15}, c 5-3/.style={fill=ovOff!15},
              c 6-1/.style={fill=ovDum}, c 6-2/.style={fill=ovDum}, c 6-3/.style={fill=ovDum},
              c 7-1/.style={fill=ovDum}, c 7-2/.style={fill=ovDum}, c 7-3/.style={fill=ovDum}]
    \ovgrid{D}{4.0,4.47}{7}{3}{\ds}
\end{scope}
\foreach \c/\h in {1/{$x_1$},2/{$x_2$},3/{$y$}}{
    \node[anchor=base, font=\scriptsize] at ($(D-1-\c.north)+(0,0.07)$) {\h};
}
\draw[decorate, decoration={calligraphic brace, amplitude=3pt}, line width=0.6pt]
    ($(D-5-1.south west)+(-0.07,0.02)$) -- ($(D-1-1.north west)+(-0.07,-0.02)$);
\node[anchor=east, align=right, font=\scriptsize] (Dlbl) at ($(D-2-1.south west)+(-0.16,0)$) {training\\set $\calD$};
\ovcom{cD}{3.4,3.2}{$C_\calD$}
\draw[flow] (Dlbl.south -| cD.north) -- (cD.north);
\node[anchor=north, align=center, font=\scriptsize] at (D-7-2.south) {+ $K$ dummy\\rows};

% the compressor: 12 blocks of feature attention, sample attention and MLP.
% Grids show 3 training rows and 1 dummy row (row 4).
\def\cs{0.32}
\draw[ovOff, dashed, rounded corners=3pt, line width=0.6pt, fill=white] (5.05,1.2) rectangle (10.1,4.72);
\node[anchor=south, font=\small\bfseries, text=ovOff!85!black] at (7.5,1.25) {Compressor};
\tikzset{dummyrow/.style={c 4-1/.style={fill=ovDum}, c 4-2/.style={fill=ovDum}, c 4-3/.style={fill=ovDum}}}

% feature attention: a cell attends to the other cells of its row
\begin{scope}[dummyrow, c 1-1/.style={fill=ovOff!25}, c 1-2/.style={fill=ovOff!75}, c 1-3/.style={fill=ovOff!25}]
    \ovgrid{fa}{5.45,4.05}{4}{3}{\cs}
\end{scope}
\draw[attn] (fa-1-1.north) .. controls +(0,0.3) and +(0,0.3) .. ($(fa-1-2.north)+(-0.07,0)$);
\draw[attn] (fa-1-3.north) .. controls +(0,0.3) and +(0,0.3) .. ($(fa-1-2.north)+(0.07,0)$);
\node[align=center, anchor=north, font=\scriptsize] at (fa-4-2.south) {feature\\attention};

% sample attention: training and dummy cells attend to the training cells of their column
\begin{scope}[dummyrow, c 1-3/.style={fill=ovOff!25}, c 2-3/.style={fill=ovOff!75}, c 3-3/.style={fill=ovOff!25},
              c 4-3/.style={fill=ovOff!75}]
    \ovgrid{ia}{6.95,4.05}{4}{3}{\cs}
\end{scope}
% training rows attend to each other (inner arcs into row 2)
\draw[attn] ($(ia-1-3.east)+(0,-0.04)$) .. controls +(0.22,0) and +(0.22,0) .. ($(ia-2-3.east)+(0,0.07)$);
\draw[attn] ($(ia-3-3.east)+(0,0.06)$) .. controls +(0.22,0) and +(0.22,0) .. ($(ia-2-3.east)+(0,-0.07)$);
% the dummy row attends to the training rows
\draw[attn] ($(ia-3-3.east)+(0,-0.06)$) .. controls +(0.22,0) and +(0.22,0) .. ($(ia-4-3.east)+(0,0.07)$);
\draw[attn] ($(ia-1-3.east)+(0,0.08)$) .. controls +(0.5,0) and +(0.5,0) .. ($(ia-4-3.east)+(0,-0.07)$);
\node[align=center, anchor=north, font=\scriptsize] at (ia-4-2.south) {sample\\attention};

% MLP applied to every cell independently
\begin{scope}[dummyrow, c 1-2/.style={fill=ovOff!75}]
    \ovgrid{ml}{8.8,4.05}{4}{3}{\cs}
\end{scope}
\node[draw=black!70, fill=white, font=\tiny\bfseries, inner sep=1.5pt, rounded corners=1pt, anchor=south]
    (mlpbox) at ($(ml-1-2.north)+(0,0.2)$) {MLP};
\draw[attn] ($(ml-1-2.north)+(-0.07,0)$) -- ($(mlpbox.south)+(-0.07,0)$);
\draw[attn] ($(mlpbox.south)+(0.07,0)$) -- ($(ml-1-2.north)+(0.07,0)$);
\node[align=center, anchor=north, font=\scriptsize] at (ml-4-2.south) {per-cell\\MLP};

% data flow through the block, and the loop over the 12 blocks
\draw[flow] ($(fa-2-3.east)+(0.06,0)$) -- ($(ia-2-1.west)+(-0.06,0)$);
\draw[flow] ($(ia-2-3.east)+(0.47,0)$) -- ($(ml-2-1.west)+(-0.06,0)$);
\draw[flow, ovOff!85!black, rounded corners=4pt]
    ($(ml-2-3.east)+(0.06,0)$) -- (9.95,3.57) -- (9.95,4.5)
    -- node[below, pos=0.5, font=\small\bfseries, inner sep=2pt] {$\times 12$}
    (5.22,4.5) -- (5.22,3.57) -- ($(fa-2-1.west)+(-0.06,0)$);

% inputs to the compressor
\draw[flow] ($(D-1-3.east |- 0,3.57)+(0.05,0)$) -- ($(fa-2-1.west)+(-0.06,0)$);
\draw[flow] ($(model.east)+(0,-0.45)$) -- node[below, pos=0.9, inner sep=1.5pt] {$\calM$} (5.05,1.5);

% KV cache of the K compressed (dummy) rows
\node[cylinder, shape border rotate=90, aspect=0.25, draw=ovOff!85!black, fill=ovOff!15,
      minimum width=0.85cm, minimum height=0.95cm, inner sep=1pt] (kv) at (10.9,3.57) {$\kv$};
\node[font=\scriptsize, anchor=north, align=center] (kvlbl) at (kv.south) {$\kv$ cache\\($K$ rows)};
\draw[flow] (10.1,3.57) -- (kv.west);
\ovcom{cKV}{10.9,1.95}{$C_\kv$}
\draw[flow] (kvlbl.south) -- (cKV.north);

% proof of ICL
\node[prf] (poff) at (6.4,0.7) {$\pi_\off$};
\node[anchor=west] at (poff.east) {proof of ICL};
\node[wrt] at ($(poff.south west)+(0,-0.04)$) {w.r.t.\ $C_\calM$, $C_\calD$, $C_\kv$};
\draw[flow, ovPrf] (poff.north |- 0,1.2) -- (poff.north);

% ------------------------------------------------------------------ 3. online queries
% compressed rows (rows 1-2, centred at y = 3.57, read from the cache) and test row
\def\os{0.5}
\draw[ovOn, dashed, rounded corners=3pt, line width=0.6pt, fill=white] (13.4,1.85) rectangle (15.95,4.55);
\node[anchor=south, font=\small\bfseries, text=ovOn!85!black] at (14.675,1.9) {Predictor};
\begin{scope}[c 1-1/.style={fill=ovDum}, c 1-2/.style={fill=ovDum}, c 1-3/.style={fill=ovDum},
              c 2-1/.style={fill=ovDum}, c 2-2/.style={fill=ovDum}, c 2-3/.style={fill=ovDum},
              c 3-1/.style={fill=ovOn!12},  c 3-2/.style={fill=ovOn!12},  c 3-3/.style={fill=ovOn!40}]
    \ovgrid{q}{13.65,4.07}{3}{3}{\os}
\end{scope}
\foreach \c/\h in {1/{$x_1$},2/{$x_2$},3/{$y$}}{
    \node[anchor=base] at ($(q-1-\c.north)+(0,0.08)$) {\h};
}
\node[font=\small\bfseries] at (q-3-3) {?};

\draw[decorate, decoration={calligraphic brace, amplitude=3pt}, line width=0.6pt]
    ($(q-2-1.south west)+(-0.33,0.03)$) -- ($(q-1-1.north west)+(-0.33,-0.03)$);
\node[anchor=east, align=right, font=\scriptsize] (trlbl) at ($(q-1-1.south west)+(-0.43,0)$) {compressed\\rows};
\draw[decorate, decoration={calligraphic brace, amplitude=2.5pt}, line width=0.6pt]
    ($(q-3-1.south west)+(-0.33,0.04)$) -- ($(q-3-1.north west)+(-0.33,-0.04)$);
\node[anchor=east, font=\scriptsize] at ($(q-3-1.west)+(-0.43,0)$) {test row};

% the compressed rows are read from the cache
\draw[flow, dashed, ovOff!85!black] (kv.east) -- (trlbl.west |- kv.east);

% the test row attends to the compressed rows
\draw[attn] (q-1-3.east) .. controls +(0.6,0) and +(0.6,0) .. ($(q-3-3.east)+(0,-0.1)$);
\draw[attn] (q-2-3.east) .. controls +(0.3,0) and +(0.3,0) .. ($(q-3-3.east)+(0,0.1)$);

% prediction and proof of inference
\node[draw=ovOn, fill=white, rounded corners=2pt, minimum height=0.48cm, inner sep=2.5pt] (yhat) at (16.85,2.82) {$\hat{y}$};
\draw[flow] (15.95,2.82) -- (yhat.west);

\node[prf] (pon) at (14.05,0.7) {$\pi_\on$};
\node[anchor=west] at (pon.east) {proof of inference};
\node[wrt] at ($(pon.south west)+(0,-0.04)$) {w.r.t.\ $C_\calM$, $C_\kv$};
\draw[flow, ovPrf] (pon.north |- 0,1.85) -- (pon.north);

\end{tikzpicture}